\documentclass{llncs-techreport}
\ifdefined\pdfminorversion\pdfminorversion=7\relax\fi

\usepackage{silence}
\PassOptionsToPackage{hyphens}{url}
\usepackage[T1]{fontenc}
\usepackage[english]{babel}
\usepackage{amsmath,amssymb}
\usepackage{mathtools}
\usepackage{lmodern}
\usepackage{mleftright}
\mleftright
\usepackage{xcolor}
\definecolor{blue}{HTML}{4169E3}
\usepackage{graphicx}
\usepackage{wrapfig}
\usepackage{needspace}
\makeatletter
\newlength{\wrapclearance}
\newcommand{\finishwrap}{\par
  \ifnum\c@WF@wrappedlines>1
    \begingroup
      \wrapclearance=\baselineskip
      \multiply\wrapclearance by \c@WF@wrappedlines
      \advance\wrapclearance by -\baselineskip
      \vspace*{\wrapclearance}\endgroup
  \fi
  \WFclear
}
\makeatother

\usepackage{caption}
\allowdisplaybreaks[1]
\usepackage{booktabs}
\usepackage{array,tabularx,multirow}
\usepackage{tikz}
\usetikzlibrary{arrows.meta,positioning,calc,fit,backgrounds,shapes.geometric}
\definecolor{inkblue}{HTML}{184771}
\definecolor{tealmark}{HTML}{00776F}
\definecolor{warmmark}{HTML}{A3441A}
\usepackage[section]{placeins}
\usepackage[activate={true,nocompatibility},final,protrusion=true,expansion=true]{microtype}
\microtypesetup{tracking=true,stretch=20,shrink=20,step=1}
\makeatletter\@secpenalty=-250\makeatother
\AtBeginDocument{\setlength{\parskip}{0pt}\setlength{\parindent}{1.1em}\setlength{\abovedisplayskip}{7pt plus 2pt minus 2pt}\setlength{\belowdisplayskip}{7pt plus 2pt minus 2pt}\setlength{\abovedisplayshortskip}{3pt plus 1pt}\setlength{\belowdisplayshortskip}{5pt plus 1pt minus 2pt}}
\makeatletter
\renewcommand\subsection{\@startsection{subsection}{2}{\z@}{-12pt plus -3pt minus -2pt}{5pt plus 1pt minus 1pt}{\normalfont\normalsize\bfseries\boldmath}}
\renewcommand\paragraph{\@startsection{paragraph}{4}{\z@}{-7pt plus -2pt minus -1pt}{-0.5em}{\normalfont\normalsize\itshape}}
\makeatother
\usepackage[breaklinks,colorlinks=true,linkcolor=black,citecolor=black,urlcolor=blue]{hyperref}
\usepackage[capitalize,noabbrev]{cleveref}

\usetikzlibrary{plotmarks}
\hypersetup{
  bookmarksdepth=2,
  bookmarksnumbered=true,
  pdftitle={Scheduling Cloud DNN Inference in Autonomous CPS},
  pdfauthor={Cem Baykal, Prateek Ganguli, Tingan Zhu, and Samarjit Chakraborty},
  pdfsubject={Scheduling delayed cloud perception in autonomous cyber-physical systems}
}
\begin{document}
\title{Scheduling Cloud DNN Inference in Autonomous CPS\thanks{A shorter version of this work appeared at the 2026 IEEE International Conference on Omni Layer Intelligent Systems (COINS)~\cite{baykal2026cloud}.}}
\author{Cem Baykal$^*$ \and Prateek Ganguli$^*$ \and Tingan Zhu$^*$ \and Samarjit Chakraborty$^{*\dagger}$}
\institute{$^*$The University of North Carolina at Chapel Hill, USA\\
$^\dagger$TUM Institute for Advanced Study, Germany\\
\email{\{cembay,pganguli,tingan,samarjit\}@cs.unc.edu}}
\maketitle
\pagestyle{plain}
\thispagestyle{plain}

\begin{abstract}
A fundamental problem in cloud robotics is to determine when a robot should request remote perception while continuing to control its motion locally. A request consumes communication and computing resources, and its result describes an earlier state of the robot. We study autonomous cyber-physical systems in which an onboard deep neural network (DNN) processes every observation and a cloud DNN provides a second estimate for selected observations. The objective is to reduce the frequency of cloud inference while limiting deviations from a reference trajectory. Existing approaches to robot offloading select a prediction source or allocate a communication budget according to prediction quality and cost. In our formulation, the local controller has already issued a command when the scheduler decides whether to request a correction for subsequent commands. We use this control response to assess the relevance of a change in perception. The proposed Shift-Response Policy (SRP) combines normalized changes in the local estimates and the issued commands to determine a request probability. SRP includes the current sample in its running statistics, whereas a second policy, SRP-o, uses the preceding statistics. We derive conditions under which a delayed correction reduces estimation error and establish bounds on observation age. In closed-loop simulations on seven held-out F1TENTH circuits with a delay of 20 control periods, SRP requested cloud inference on 4.367\% of steps, compared with 6.670\% for the lowest-rate periodic policy evaluated. This represents a 34.5\% reduction in requests per step. The mean maximum cross-track error decreased from 55.824 to 53.067\,cm, while the root mean square error increased by 0.088\,cm.
\keywords{cyber-physical systems \and cloud robotics \and edge--cloud perception \and feedback control \and communication scheduling}
\end{abstract}

\section{Introduction}\label{sec:intro}

To illustrate the problem studied in this paper, consider an autonomous vehicle approaching a bend in a racetrack. The vehicle uses a laser scan to estimate its distance from the left wall. Suppose that the onboard estimator gives a distance of 1.10\,m and that the vehicle transmits the same scan to a cloud server for a second estimate. The server returns a value of 1.00\,m after 20 control periods. During this interval, the vehicle has continued to move under local control, and the current onboard estimate is 0.85\,m.

The two estimates available upon receipt of the reply refer to different vehicle positions. The onboard estimator has registered a change of $0.85-1.10=-0.25$\,m since the request. Applying this change to the cloud estimate gives a current distance of $1.00-0.25=0.75$\,m. Equivalently, the controller can compare the two estimates of the \emph{same} scan and subtract their difference of 10\,cm from the current onboard estimate. This correction is appropriate if the cloud estimate was accurate and the onboard estimator continues to overestimate the distance by 10\,cm. If the local bias has disappeared, applying the correction introduces a 10\,cm error, even if the cloud estimate was exact.

The example illustrates two coupled decisions. The first concerns \emph{how to use an estimate after it arrives}. The second, which is the principal subject of this paper, concerns \emph{when to request the next estimate}. For instance, a request issued during the turn can supply a correction earlier than one issued near the exit. However, if the vehicle permits only one outstanding request, the earlier decision may preclude transmitting a more informative scan acquired near the exit. The scheduler must make this decision before it knows either the cloud estimate or the vehicle's position when the reply will arrive.

\subsection{Problem formulation and relevance to cloud robotics}

The need to schedule remote computation while maintaining local control is fundamental to cloud robotics. A robot can use computing and storage resources beyond those available on its onboard processor~\cite{kehoe2015cloud,cao2021survey}. The benefit of doing so depends on the physical task. An object model obtained remotely may remain useful for a sequence of grasps, whereas an estimate of the distance to a wall may affect steering for only a few control periods. Consequently, the value of processing an observation in the cloud depends on both the information it provides and the time at which that information can influence the motion of the robot.

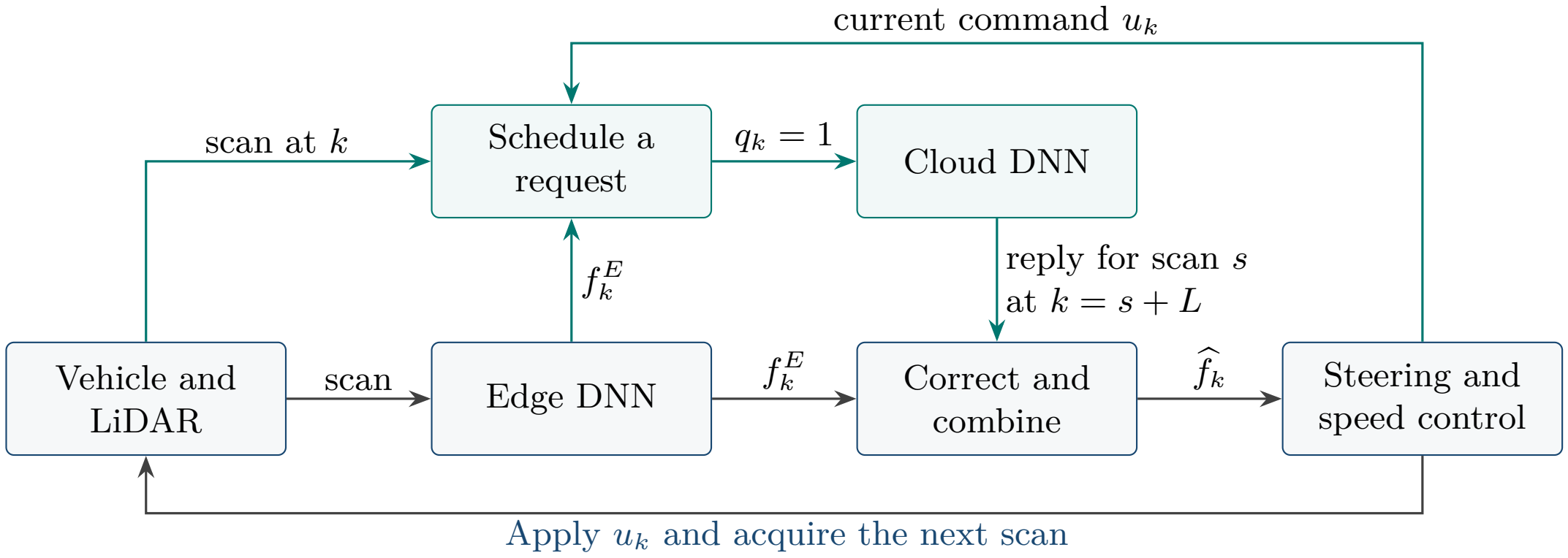
\begin{figure}[htb]
\centering
\begin{tikzpicture}[x=1cm,y=1cm,>=Stealth,font=\small,
  part/.style={draw=inkblue,fill=inkblue!4,rounded corners=2pt,minimum height=1.02cm,
    minimum width=2.53cm,inner sep=3pt,align=center},
  cloud/.style={part,draw=tealmark,fill=tealmark!5},
  arr/.style={->,semithick,draw=black!75},
  aux/.style={->,semithick,draw=tealmark},
  lbl/.style={font=\footnotesize,inner sep=2pt}]
\node[part] (car) at (0,0) {Vehicle and\\LiDAR};
\node[part] (edge) at (3.85,0) {Edge DNN};
\node[part] (fuse) at (7.7,0) {Correct and\\combine};
\node[part] (act) at (11.55,0) {Steering and\\speed control};
\node[cloud] (sched) at (3.85,2.15) {Schedule a\\request};
\node[cloud] (server) at (7.7,2.15) {Cloud DNN};
\draw[arr] (car)--node[lbl,above]{scan}(edge);
\draw[arr] (edge)--node[lbl,above]{$f^E_k$}(fuse);
\draw[arr] (fuse)--node[lbl,above]{$\widehat f_k$}(act);
\draw[arr] (act.south)--++(0,-.52) -| (car.south);
\node[lbl,below,inkblue] at (5.8,-1.03) {Apply $u_k$ and acquire the next scan};
\draw[aux] (car.north) |- node[pos=.73,lbl,above]{scan at $k$}(sched.west);
\draw[aux] (edge.north)--node[right,lbl]{$f^E_k$}(sched.south);
\draw[aux] (act.north) -- (11.55,3.22) -| node[pos=.25,lbl,above] {current command $u_k$} (sched.north);
\draw[aux] (sched)--node[lbl,above]{$q_k=1$}(server);
\draw[aux] (server.south)--node[lbl,right,align=left]{reply for scan $s$\\at $k=s+L$}(fuse.north);
\end{tikzpicture}
\caption{Local feedback and selective cloud inference. At step $k$ the scheduler observes the local estimate $f^E_k$ and the issued command $u_k$. If $q_k=1$, the vehicle also transmits the current scan. A cloud estimate received at step $k=s+L$ is associated with the scan acquired at step $s$. The local controller issues a command at every step.}
\label{fig:loop}
\end{figure}

We consider the class of autonomous cyber-physical systems (CPS) illustrated in Fig.~\ref{fig:loop}. A deep neural network (DNN) on the vehicle, referred to as the edge DNN, processes each light detection and ranging (LiDAR) scan. It estimates the distance to the left wall, the track width and the heading error relative to the local corridor. A cloud DNN estimates the same three quantities from selected scans. At each step $k$, the controller issues a steering and speed command $u_k$ using the current local estimate $f^E_k$ and any usable cloud information. The vehicle can therefore execute a complete control update in the absence of a new reply.

\paragraph{Scheduling problem.}
For a given pair of DNNs, fusion rule and feedback controller, determine at each step $k$ whether to submit the current observation for cloud inference. The decision $q_k\in\{0,1\}$ must depend only on information available through step $k$. A request at $k$ can first affect a command at $k+L$, where $L$ is the cloud delay in sampling periods. Under the admission rule used by the proposed policies, no further request can be issued before that reply is received. The objective is to reduce the fraction of control steps with a request while limiting the maximum lateral deviation from the centerline over a lap. We also compare root mean square tracking errors and examine collisions and failures to complete a lap where these outcomes are available. The maximum deviation is a safety-relevant performance measure. Establishing collision avoidance requires additional information about the track, the vehicle and the possible trajectories.

A request changes more than the age of the next available estimate. If its correction changes steering, the vehicle acquires subsequent scans from different positions. The schedule therefore affects the observations on which future scheduling decisions depend. A recorded sequence of scans can establish which requests a policy would issue on that sequence. Assessing the trajectory generated by the policy requires closing the feedback loop.

\paragraph{Relation to existing approaches.}
Robot offloading has been formulated as a sequential decision problem in which a robot may reuse an earlier prediction, compute a local prediction or query the cloud subject to a remaining communication budget~\cite{chinchali2019offloading}. Other formulations select a sequence of perception models to balance inference time against the cost of controlling the robot~\cite{ghosh2022dynamicselection}. Communication requirements can also be reduced by learning a representation that retains information relevant to the inference task or by processing a subset of observations remotely~\cite{nakanoya2021codesign,ganguli2025reducing}. These approaches provide several ways to choose a model, a representation or a frequency of inference.

Here the local prediction and the command for the current step are already available when the scheduler makes its decision. The cloud processes an observation that has already contributed to the current command. Its potential benefit lies in correcting \emph{subsequent} commands. This setting allows the scheduler to exploit information about how strongly the controller has just responded to the observed changes, without predicting the future trajectory online.

\subsection{Proposed policies and contributions}

A change in a perception output need not induce a comparable change in the control input. Suppose that a centered vehicle encounters a track that widens symmetrically by 20\,cm. The estimated left-wall distance then increases by 10\,cm. The difference between that distance and half the track width remains unchanged. If the heading and speed also remain unchanged, a substantial change in the estimated geometry may require no adjustment to the command. Conversely, applying a newly received cloud correction can change the command even when consecutive local estimates are nearly identical.

The central technical idea is to combine the magnitude of the change in the local perception outputs with the magnitude of the change in the command actually issued by the feedback controller. We propose the \emph{Shift-Response Policy} (SRP) and a second variant, \emph{SRP-o}. Each policy normalizes the increments in individual features and commands by their recent magnitudes. It then multiplies the resulting measures of feature shift and control response and compares this product with a running baseline. This comparison determines the probability of requesting cloud inference when a request is admissible. Normalization permits the scheduler to combine quantities measured in different units and to adapt to the recent operating conditions. The product makes the decision sensitive to the extent to which both perception and control have changed.

The two policies differ in the order of scoring and updating their statistics. SRP incorporates the current increments before evaluating their normalized magnitudes and updates the baseline before computing the final ratio. SRP-o uses the preceding scales and baseline throughout the decision. Both operate causally and require only a single local DNN evaluation per step. Since neither signal can identify a persistent estimation bias from increments alone, both policies initiate cloud communication at startup and enforce a refresh after a prescribed interval without a reply.

The paper makes three contributions. First, we derive the error of a time-aligned cloud correction and characterize how the persistence of the local error affects the choice of fusion weight. Second, we develop the two scheduling policies and derive bounds on the intervals between requests and on the age of the remote observations under fixed delay and reliable delivery. These bounds distinguish the effect of limiting outstanding requests from the effect of selecting particular scans. Third, we compare the two policies with periodic, randomized, threshold-based and uncertainty-based alternatives in closed-loop simulations on the F1TENTH platform~\cite{okelly2019f1tenth}.

At a delay of 20 steps, SRP and SRP-o request cloud inference on $4.367\%$ and $4.289\%$ of steps, respectively, or approximately once every 23 steps. Both yield smaller mean maximum cross-track errors than the lowest-rate periodic policy evaluated, which requests inference every 15 steps and achieves a slightly lower root mean square error. An uncertainty-based policy using Monte Carlo dropout achieves a smaller mean maximum error at a substantially higher request rate. These results motivate separate comparisons of communication cost, peak deviation and average tracking performance.

\paragraph{Organization of the paper.}
Sections~\ref{sec:feedback} and~\ref{sec:correction} present the feedback model and analyze delayed feature correction. Section~\ref{sec:robotics} compares the scheduling problem with related formulations in cloud robotics. Sections~\ref{sec:metrics}--\ref{sec:shift} introduce the evaluation criteria, the reference policies and the proposed algorithms. Section~\ref{sec:evaluation} presents the experimental results. Section~\ref{sec:extensions} develops extensions to variable delays, safety analysis and shared services. Section~\ref{sec:related} relates the design to work on perception, control and real-time systems, and Section~\ref{sec:conclusion} concludes the paper.

\section{Perception and Control with Delayed Cloud Inference}\label{sec:feedback}

The scheduling problem depends on the information available when the controller issues a command and the earliest time at which a new request can influence the vehicle. We specify these dependencies for the architecture in Fig.~\ref{fig:loop}. We first describe the order of sensing, control and communication within a sampling period. We then derive the correction that combines a delayed cloud estimate with a current local estimate and show how this correction affects steering. The derivation identifies the two signals available to the proposed scheduling policies, namely the local feature vector and the command issued by the controller. It also provides the basis for the error analysis in Section~\ref{sec:correction}.

\subsection{Sampled feedback and the order of execution}

Let $T$ denote the period of the local control loop and $k$ the nonnegative integer indexing successive updates. We describe the sampled feedback loop by the equations~\cite{astrom2008feedback}
\begin{equation}
 z_k=h(x_k,\nu_k),\qquad
 u_k=\pi(\widehat f_k,x^{\rm loc}_k),\qquad
 x_{k+1}=F_T(x_k,u_k,\xi_k).
 \label{eq:plant}
\end{equation}
The physical state $x_k$ includes the vehicle's pose and speed. For a given track, the observation map $h$ relates this state and the sensor noise $\nu_k$ to the LiDAR scan $z_k$. The controller $\pi$ uses the estimated track features $\widehat f_k$ and the available local state information $x^{\rm loc}_k$ to determine the command $u_k$. The map $F_T$ describes the vehicle's motion over one sampling period under this command and a possible disturbance $\xi_k$. Equation~\eqref{eq:plant} makes no particular choice of vehicle dynamics. It identifies how a change in the estimate at step $k$ can affect the command, the subsequent state and hence the observation at step $k+1$.

The onboard network computes $f^E_k=g_E(z_k)$ at every step. The binary variable $q_s$ specifies whether the vehicle transmits the observation at step $s$ for remote inference. If $q_s=1$, the cloud computes $f^C_s=g_C(z_s)$. If $q_s=0$, only the onboard network processes that observation. In the fixed-delay model, a request at $s$ yields a result at $s+L$, where $L\geq 1$ is an integer. The subscript on each raw network output identifies its source scan. For example, with $L=20$, the result received at step 120 for a request at step 100 is denoted by $f^C_{100}$. We also use $D_{\rm cloud}$ to denote $L$ in the experimental setting.

At step $k$, the vehicle first processes any replies due at that step, computes the local estimate and fuses the available information. The controller then issues $u_k=(\delta_k,v_k)^\top$, where $\delta_k$ is the steering angle and $v_k$ the commanded speed. Only after this operation does the scheduler determine $q_k$. This order allows the scheduler to use the current command. Since $L>0$, the reply to a request issued at step $k$ cannot influence $u_k$. We assume that the transmission itself does not delay the local command. Resource contention that invalidates this assumption would require an additional timing model.

\subsection{Observation age and elapsed time since reception}\label{sec:clocks}

Assume that all requests return successfully and in order. After processing arrivals at step $k$, the source index of the most recent available cloud result and its reception time are
\begin{equation}
 s(k)=\max\{j:q_j=1,\ j+L\le k\},\qquad r(k)=s(k)+L .
 \label{eq:source}
\end{equation}
When the set in~\eqref{eq:source} is empty, the controller uses the edge estimate alone. Once a reply has arrived, the time elapsed since the most recent reception is $h_k=k-r(k)$ steps. Substituting $s(k)=r(k)-L$ gives the \emph{age of the observation} in steps,
\begin{equation}
                 a_k=k-s(k)=L+h_k .
 \label{eq:age}
\end{equation}
At reception, $h_k$ resets to zero and $a_k$ equals $L$. The scheduler can use $h_k$ to limit the interval without a reply, whereas the estimator needs $a_k$ to assess the motion since the underlying scan. With variable delays, the difference between these quantities depends on the delay experienced by the particular observation~\cite{xu2022aoi-centric}.

\begin{figure}[htb]
\centering
\begin{tikzpicture}[x=.82cm,y=.63cm,font=\small,>=Stealth]
\fill[inkblue!4] (-.49,1.65) rectangle (12.49,.44);
\fill[tealmark!8] (8.52,.41) rectangle (9.48,-3.4);
\foreach \y/\n in {0/{Step $k$},-1/{Last scan $s(k)$},-2/{Age $a_k$},-3/{Silence $h_k$}}
   \node[anchor=east] at (-.65,\y) {\n};
\foreach \x in {0,...,12}{
   \node at (\x,0){$\x$};
   \ifnum\x<4
    \foreach \y in {-1,-2,-3}\node[black!50] at (\x,\y){--};
   \else
    \ifnum\x<11 \def\src{0}\else\def\src{7}\fi
    \node at (\x,-1){$\src$};
    \node[inkblue] at (\x,-2){$\the\numexpr\x-\src\relax$};
    \node[tealmark] at (\x,-3){$\the\numexpr\x-\src-4\relax$};
   \fi
}
\foreach \x/\y in {0/4,7/11}{
  \draw[inkblue,very thick,->] (\x,.62) -- (\y,.62);
  \fill[inkblue] (\x,.62) circle (1.7pt);
  \node[inkblue,font=\footnotesize] at (\x,1.22){send};
  \node[tealmark,font=\footnotesize] at (\y,1.22){receive};
  \draw[tealmark,densely dashed] (\y,.45)--(\y,.32);
}
\draw[black!35] (-.48,-.5)--(12.48,-.5);
\end{tikzpicture}
\caption{Observation age and time since reception for requests at steps 0 and 7 with a four-step delay. At step 9 only the result for scan 0 is available. The observation is nine steps old and five steps have elapsed since its reception. A dash denotes an undefined quantity before the first reply.}
\label{fig:time}
\end{figure}

In Fig.~\ref{fig:time}, issuing the second request at step 7 resets neither $h_k$ nor $a_k$. At step 9, using the time since the last request would assign an age of two steps to information obtained nine steps earlier. Including the source timestamp in each reply allows the controller to compute the correct age. At a constant sampling period $T$, a delay of $L$ steps corresponds to $LT$ seconds. Changing the sampling frequency can therefore change the scheduler's behavior even when communication and computation delays in seconds remain fixed.

\subsection{Temporal alignment and feature fusion}

Both networks estimate the same three quantities. At a given cross section of the track, let $d_k^{\rm left}$ denote the vehicle's distance from the left wall, $w_k$ the track width and $e^\psi_k$ the heading error relative to the local corridor. The feature vector and the implied distance from the right wall are
\begin{equation}
 f_k=(d_k^{\rm left},w_k,e^\psi_k)^\top,\qquad
 d_k^{\rm right}=w_k-d_k^{\rm left}.
 \label{eq:features}
\end{equation}
Distances and width are measured in meters and heading error in radians. The second identity assumes that the distances refer to the same transverse section. It need not hold for distances to independently selected nearest points on curved walls. We use a common angle convention and unwrap local differences whenever the angles cross a branch cut.

At the reception step $k=s+L$, the vehicle has both the archived edge estimate $f^E_s$ and the current edge estimate $f^E_k$. Their difference estimates the change in features between acquisition and reception. Adding this change to the cloud result gives
\begin{align}
 \widetilde f^C_k
 &= f^C_s+(f^E_k-f^E_s) \notag\\
 &= f^E_k+c_s,\qquad c_s=f^C_s-f^E_s .
 \label{eq:align}
\end{align}
The first expression advances the cloud estimate to the reception step. The second specifies an equivalent implementation. The vehicle stores the local estimate with the request identifier, computes the difference between the remote and local estimates of the \emph{same} scan and adds this difference to the current local estimate. Computing $c_s$ requires no vehicle model. The extent to which $c_s$ corrects the current error depends on the persistence of the local error, as quantified in Section~\ref{sec:correction}.

Let $W_k$ be a diagonal matrix with one weight $\alpha_{i,k}\in[0,1]$ for each of the three components. The fused estimate is
\begin{equation}
 \widehat f_k=(I-W_k)f^E_k+W_k\widetilde f^C_k=f^E_k+W_kc_s .
 \label{eq:blend}
\end{equation}
Substituting~\eqref{eq:align} into the first expression gives the second because $(I-W_k)+W_k=I$. In component form,
\begin{align}
 \widehat d^{\rm left}_k&=d^{E,\rm left}_k+
    \alpha_{{\rm left},k}(d^{C,\rm left}_s-d^{E,\rm left}_s),\notag\\
 \widehat w_k&=w^E_k+\alpha_{{\rm track},k}(w^C_s-w^E_s),\label{eq:features-blend}\\
 \widehat e^\psi_k&=e^{\psi,E}_k+\alpha_{{\rm heading},k}
                  (e^{\psi,C}_s-e^{\psi,E}_s).\notag
\end{align}
A weight of zero retains the local estimate of that feature, while a weight of one applies the full correction derived from scan $s$. Deriving the right-wall distance from the fused width and left-wall distance preserves the geometric constraint in~\eqref{eq:features}. An independent estimate of the right-wall distance would require an additional consistency condition.

\paragraph{Use of a correction between successive replies.}
The planner supports fixed weights and weights that decrease with age. For the analysis between arrivals, we retain the latest correction $c_{s(k)}$ and recompute $f^E_k$ at every step. This convention is equivalent to updating the aligned estimate at the last reception $r=r(k)$ by each subsequent edge increment. Indeed, with $s=s(k)$, the successive increments telescope to give
\[
 \widetilde f^C_r+\sum_{j=r+1}^k(f^E_j-f^E_{j-1})
  =f^E_r+c_s+(f^E_k-f^E_r)=f^E_k+c_s .
\]
Holding the entire aligned vector $\widetilde f^C_r$ fixed would omit subsequent edge increments from the cloud term of~\eqref{eq:blend}, although the local term would continue to change. The identity at reception in~\eqref{eq:align} holds independently of the convention adopted between arrivals and of the particular function used for age-dependent attenuation.

\subsection{Effect of the fused estimates on the steering command}\label{sec:geometry}

The reactive controller computes a target point in a coordinate frame fixed to the vehicle. Let $\ell_k>0$ denote the current look-ahead distance and $k_{\rm lat}$ the lateral gain. Under the planner's sign convention, the lateral offset of the target is
\begin{align}
 y_k^{\rm target}
 &= k_{\rm lat}\left(\frac{\widehat d^{\rm left}_k-\widehat d^{\rm right}_k}{2}
                       +\ell_k\sin\widehat e^\psi_k\right) \notag\\
 &= k_{\rm lat}\left(\widehat d^{\rm left}_k-\tfrac12\widehat w_k
                       +\ell_k\sin\widehat e^\psi_k\right).
 \label{eq:target}
\end{align}
Substitution of $\widehat d^{\rm right}_k=\widehat w_k-\widehat d^{\rm left}_k$ yields the second expression. For a fixed width, a lateral displacement of one centimeter increases one wall distance by a centimeter and decreases the other by the same amount. The difference therefore changes by two centimeters, which accounts for the factor $1/2$. The heading term projects the look-ahead segment onto the lateral axis.

In the example of Section~\ref{sec:intro}, the left-distance correction is $1.00-1.10=-0.10$\,m. With $\alpha_{\rm left}=0.8$, the fused left-wall distance is $0.85-0.08=0.77$\,m. A fused width of 2\,m implies a right-wall distance of $1.23$\,m. For unit gain, $\ell_k=2$\,m and $\widehat e^\psi_k=0.05$ radians, substitution into~\eqref{eq:target} gives
\[
       y_k^{\rm target}=0.77-1+2\sin(0.05)\simeq-0.1300\,\text{m}.
\]
Without the correction the target offset would be approximately $-0.0500$\,m. The tracking law determines how this 8\,cm change affects the steering command.

\paragraph{Geometric tracking by pure pursuit.}
In the pure pursuit construction, the rear axle is at the origin, the $x$-axis is aligned with the forward direction and the target has coordinates $(x_t,y_t)$~\cite{coulter1992implementation}. A circle tangent to the forward axis at the origin has center $(0,R)$, where $R$ is signed. Substituting the target into $x_t^2+(y_t-R)^2=R^2$ and canceling $R^2$ gives $2Ry_t=x_t^2+y_t^2$. For a kinematic bicycle of wheelbase $b$ with no slip, $\tan\delta=b/R$. The corresponding curvature and steering angle are
\begin{equation}
 \kappa=\frac{1}{R}=\frac{2y_t}{x_t^2+y_t^2},\qquad
 \delta=\arctan(b\kappa)
 \label{eq:pursuit}
\end{equation}
with limiting steering angle zero for a target directly ahead. For a Euclidean target distance of 2\,m and $b=0.33$\,m, the steering angles with and without the correction are approximately $-0.02145$ and $-0.00826$ radians, respectively. This calculation isolates the geometric effect at a fixed target distance. The planner in the experiments adapts its look-ahead distance and reduces speed with increasing steering demand or corridor asymmetry. The example imposes no particular functional form on either adaptation.

\section{Effect of Delayed Corrections on Estimation and Control}\label{sec:correction}

Section~\ref{sec:feedback} established how to align a remote estimate with the current local observation using quantities already computed by the edge network. The value of scheduling a request depends on whether the resulting correction remains informative at the time of use. We first derive the conditions under which the correction reduces the error of a single feature, such as the left-wall distance. We then derive a fusion weight that minimizes mean squared error and a deterministic bound under assumptions on error variation. Finally, we examine how the errors of all three features interact in the steering law and propagate along a trajectory. The true errors enter this analysis solely to characterize the effects of fusion. The proposed schedulers need no access to those errors at run time.

\subsection{Residual error after temporal alignment}

Suppress the component index and let $f_j$ denote the true scalar feature at step $j$. Define the local and remote estimation errors by $f^E_j=f_j+e^E_j$ and $f^C_j=f_j+e^C_j$. Substituting these identities into~\eqref{eq:align} gives
\begin{align}
 \widetilde f^C_k
 &= f_s+e^C_s+(f_k+e^E_k)-(f_s+e^E_s) \notag\\
 &= f_k+e^C_s+(e^E_k-e^E_s).
 \label{eq:drift}
\end{align}
The true change $f_k-f_s$ cancels when the aligned estimate is compared with $f_k$. The residual consists of the cloud error at acquisition and the \emph{change in the local error} between acquisition and use. Rapid vehicle motion can produce a small residual if the local bias is stable and the cloud error is small. Conversely, a short displacement past the end of a wall can produce a large residual if the edge network changes its interpretation of the scan.

Let $\alpha$ denote the current weight and define $d_s=e^E_s-e^C_s=-c_s$. The fused error in~\eqref{eq:blend} can be expressed as
\begin{equation}
 \widehat e_k
   = (1-\alpha)e^E_k+\alpha(e^C_s+e^E_k-e^E_s)
   = e^E_k-\alpha d_s .
 \label{eq:fusederror}
\end{equation}
The controller can compute $d_s=f^E_s-f^C_s$ at reception even though the individual errors are unknown. In general, $e^E_k$ remains unobserved. Squaring the second expression and subtracting it from the squared local error gives the reduction
\begin{equation}
     (e^E_k)^2-\widehat e_k^2
         =\alpha d_s(2e^E_k-\alpha d_s).
 \label{eq:benefit}
\end{equation}
For $\alpha>0$, the right-hand side is positive if and only if $d_s$ and $e^E_k$ have the same nonzero sign and $\alpha|d_s|<2|e^E_k|$. If $d_s=0$, fusion leaves the prediction unchanged. Opposite signs imply an increase in the error magnitude for every positive weight. Even when the signs coincide, a correction exceeding twice the magnitude of the current error increases the squared error.

Table~\ref{tab:sign} applies this condition to the example of Section~\ref{sec:intro}. Assume that the cloud estimate of 1.00\,m at acquisition was exact, so that the initial edge error was $+10$\,cm. Each row is consistent with the same network outputs available at the time of reception. A scheduler observing only those outputs cannot determine with certainty which of the three cases applies.

\begin{table}[tb]
\centering
\caption{Effect of a 10\,cm correction for three possible current local errors. The local estimate at reception is 85\,cm in all cases. Partial and full corrections yield estimates of 77\,cm and 75\,cm, respectively. The last three columns give signed errors in centimeters.}
\label{tab:sign}
\small
\begin{tabular*}{.96\linewidth}{@{\extracolsep{\fill}}lrrrr@{}}
\toprule
Initial local error & True distance (cm) & Edge alone & $\alpha=0.8$ & $\alpha=1$\\
\midrule
Persists  & 75 & $+10$ & $+2$ & $0$\\
Disappears & 85 & $0$ & $-8$ & $-10$\\
Reverses & 95 & $-10$ & $-18$ & $-20$\\
\bottomrule
\end{tabular*}
\end{table}

\subsection{Selection of the fusion weight}\label{sec:weight}

Ground-truth observations collected during development allow the designer to estimate the expected effect of fusion. Consider uses of a correction at a specified age under comparable driving conditions. Let $\mathbb E$ denote expectation over this population. For a fixed weight $\alpha$, the mean squared error is
\begin{align}
 J(\alpha)&=\mathbb E[(e^E_k-\alpha d_s)^2]
     =M-2\alpha G+\alpha^2 V, \label{eq:quadratic}\\
 M&=\mathbb E[(e^E_k)^2],\qquad
 G=\mathbb E[e^E_kd_s],\qquad V=\mathbb E[d_s^2]. \notag
\end{align}
The second moments are uncentered and thus retain the effect of a persistent bias. If $V=0$, then $d_s=0$ almost surely and all weights yield the same error. For $V>0$, completing the square gives
\[
       J(\alpha)=M-G^2/V+V(\alpha-G/V)^2 .
\]
The unconstrained minimizer is $G/V$. The last term increases with the squared distance from this value, so the constrained minimizer is the nearest point in $[0,1]$,
\begin{equation}
       \alpha^\star=\min\{1,\max\{0,G/V\}\}.
       \label{eq:optimal}
\end{equation}
A large disagreement between the networks contributes to $V$. Its usefulness depends on $G$, which measures how well the signed disagreement predicts the \emph{current} local error. For $G<0$, the unconstrained solution would reverse the direction of the correction. The best admissible weight in this case is zero.

\paragraph{Dependence on temporal correlation.}
Assume zero-mean edge errors with variance $\sigma_E^2>0$ at both times and correlation $r_a$ at lag $a=k-s$. Let the cloud error have zero mean and variance $\sigma_C^2$ and be uncorrelated with both edge errors. Expanding the products in~\eqref{eq:quadratic} gives
\[
\begin{aligned}
 G&=\mathbb E[e^E_ke^E_s]-\mathbb E[e^E_ke^C_s]=r_a\sigma_E^2,\\
 V&=\mathbb E[(e^E_s)^2]-2\mathbb E[e^E_se^C_s]+\mathbb E[(e^C_s)^2]
     =\sigma_E^2+\sigma_C^2 .
\end{aligned}
\]
For $0\le r_a\le 1$, the ratio $G/V$ lies in $[0,1]$, yielding
\begin{equation}
       \alpha^\star(a)=\frac{r_a}{1+\sigma_C^2/\sigma_E^2}.
       \label{eq:weightage}
\end{equation}
At unit correlation the weight on the cloud estimate is $\sigma_E^2/(\sigma_E^2+\sigma_C^2)$, which assigns greater weight to the more precise measurement. At other nonnegative correlations the persistence of the edge error scales this weight by $r_a$. For a perfect cloud estimate and uncorrelated edge errors, the optimal weight is zero. For the same perfect cloud estimate and a random edge bias that remains constant over the interval, the optimal weight is one.

\begin{figure}[tb]
\centering
\begin{tikzpicture}[x=8.3cm,y=1.95cm,font=\small,>=Stealth]
\foreach \v in {0.5,1,1.5,2}
  \draw[black!15] (0,\v) -- (1,\v);
\foreach \v in {0,.2,.4,.6,.8,1}
  \draw[black!65] (\v,0) -- ++(0,-.045) node[below,font=\footnotesize] {\pgfmathprintnumber{\v}};
\foreach \v in {0,0.5,1,1.5,2}
  \draw[black!65] (0,\v) -- ++(-.012,0) node[left,font=\footnotesize] {$\v$};
\draw[black!75,->] (0,0)--(1.05,0);
\draw[black!75,->] (0,0)--(0,2.43);
\draw[black!50,densely dashed] (0,1)--(1,1) node[right,black!75,font=\footnotesize]{edge alone};
\foreach \r/\col/\pos in {0/warmmark/0,0.4/inkblue/.32,0.9/tealmark/.72}{
 \draw[\col,line width=1pt,domain=0:1,samples=61] plot (\x,{1-2*\r*\x+1.25*\x*\x});
 \node[right,\col] at (1,{2.25-2*\r}) {$r_a=\r$};
 \filldraw[fill=white,draw=\col,line width=.9pt] (\pos,{1-2*\r*\pos+1.25*\pos*\pos}) circle(2.4pt);
}
\node[rotate=90] at (-.137,1.23) {Relative squared error $J(\alpha)/M$};
\node at (.5,-.45){Cloud weight $\alpha$};
\end{tikzpicture}
\caption{Mean squared error relative to local inference alone when the cloud standard deviation is half the local standard deviation. Circles mark the minimizing weights. At $r_a=0.4$, a full correction increases the error, whereas the optimal partial correction reduces it.}
\label{fig:weights}
\end{figure}
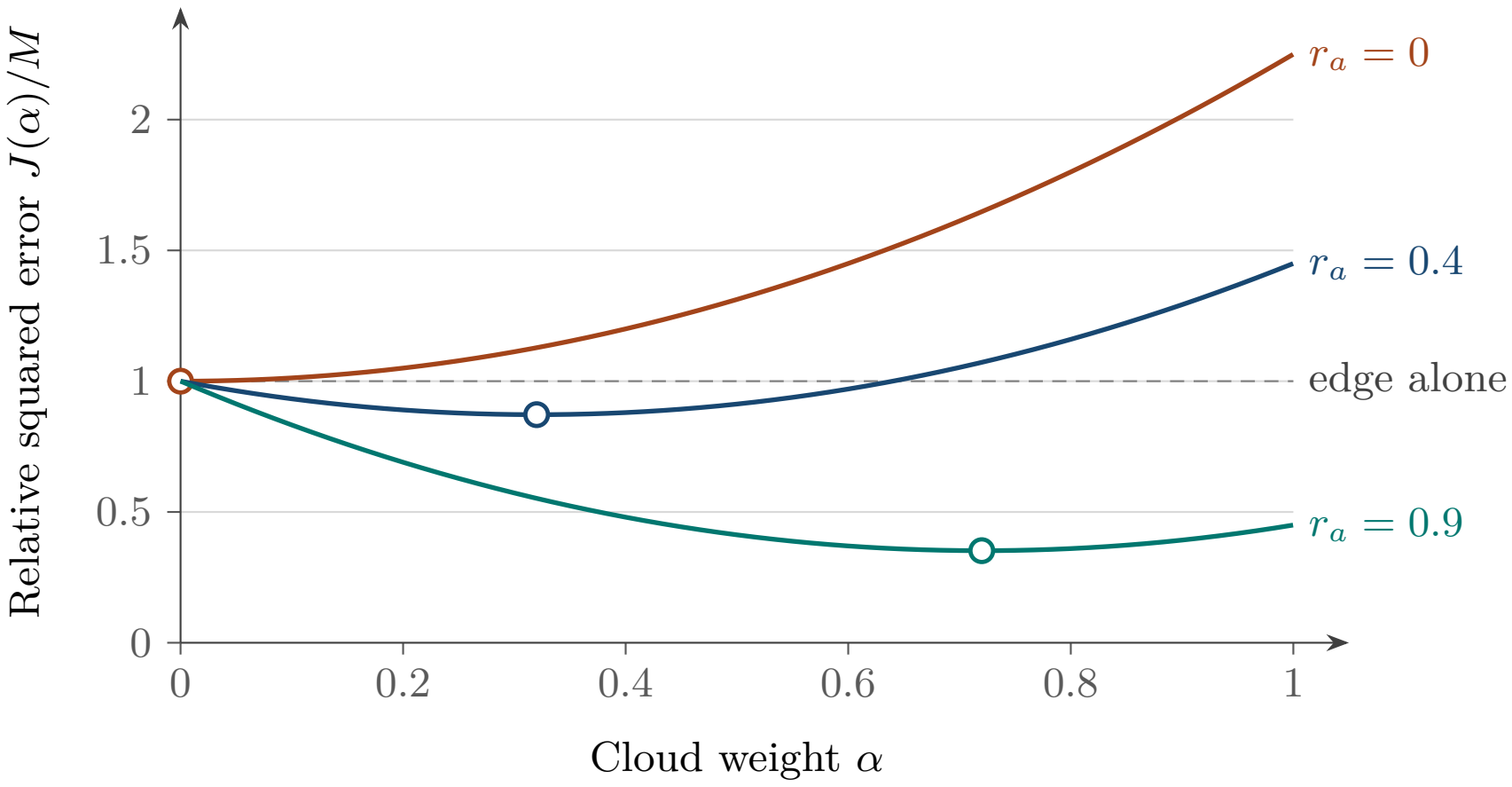

For example, $\sigma_E=10$\,cm and $\sigma_C=5$\,cm give $J(\alpha)/M=1-2r_a\alpha+1.25\alpha^2$. At $r_a=0.4$, the minimizing weight in Fig.~\ref{fig:weights} is $0.32$. The corresponding ratio is $0.872$, whereas the full correction gives $1.45$. Decreasing error correlation with age therefore provides a rationale for attenuating older corrections. The appropriate attenuation depends on the underlying error statistics. The two DNNs can exhibit correlated errors because they process the same scan. In addition, SRP and SRP-o select particular scans for transmission. Moments estimated over uniformly sampled data may differ from the moments conditional on selection, delivery and the age at which the correction is used. The latter determine the weight in~\eqref{eq:optimal}.

\paragraph{Deterministic bound under bounded error variation.}
Suppose $|e^E_j|\le b_E$, $|e^C_s|\le b_C$ and $|e^E_{j+1}-e^E_j|\le g$. Expressing $e^E_k-e^E_s$ as a sum of $a$ successive increments and applying the triangle inequality gives $|e^E_k-e^E_s|\le ag$. Independently, $|e^E_k|+|e^E_s|\le 2b_E$. Applying the tighter of the two bounds to the first expression in~\eqref{eq:fusederror} yields
\begin{equation}
  |\widehat e_k|\le (1-\alpha)b_E+
     \alpha\bigl(b_C+\min\{ag,2b_E\}\bigr).
  \label{eq:envelope}
\end{equation}
For $b_E=10$\,cm, $b_C=2$\,cm and $g=0.3$\,cm per step, a full correction gives an error bound of $2+20(0.3)=8$\,cm at age 20. At age 30 the bound increases to $2+30(0.3)=11$\,cm. The latter bound no longer certifies an improvement over the local bound of 10\,cm, although the actual error can still be small. The upper bound in~\eqref{eq:envelope} is affine in $\alpha$. Its minimum is attained at an endpoint unless the two endpoint values coincide, in which case every admissible weight gives the same bound. The mean squared error in~\eqref{eq:quadratic} can have an interior minimum.

\subsection{Propagation of feature errors through the steering law}

For fixed $\ell_k$, let $\eta=(\eta_d,\eta_w,\eta_\psi)^\top=\widehat f_k-f_k$. Subtracting the target computed from the true features from that obtained using~\eqref{eq:target} gives the exact lateral target error
\[
 \Delta y=k_{\rm lat}\bigl(\eta_d-\eta_w/2+
    \ell_k[\sin(e^\psi_k+\eta_\psi)-\sin e^\psi_k]\bigr).
\]
By the mean value theorem, the difference of the two sine terms equals $\eta_\psi\cos\theta$ for an intermediate angle $\theta$. Since $|\cos\theta|\le 1$, the triangle inequality gives
\begin{equation}
 |\Delta y|\le |k_{\rm lat}|\left(|\eta_d|+\tfrac12|\eta_w|+
      \ell_k|\eta_\psi|\right).
 \label{eq:targetbound}
\end{equation}
For small errors in the heading estimate, the first-order approximation is $\Delta y\simeq p^\top\eta$ with $p=k_{\rm lat}(1,-1/2,\ell_k\cos e^\psi_k)^\top$. The magnitude of the second derivative of the sine function is at most one. Taylor's theorem therefore bounds the omitted term by $|k_{\rm lat}|\ell_k\eta_\psi^2/2$. Holding the look-ahead distance fixed isolates the effects of the three features. A look-ahead distance that depends on the estimates would introduce an additional term through the chain rule.

For unit gain and an exact heading estimate, errors of 4\,cm in left-wall distance and 8\,cm in width cancel in the target. Eliminating only the distance error then induces a target error of magnitude 4\,cm. Consequently, minimizing each feature error separately using~\eqref{eq:optimal} need not minimize the target error. For fixed $p$, expanding $(p^\top\eta)^2$ gives an approximate mean squared target error of $p^\top\mathbb E[\eta\eta^\top]p$. The off-diagonal entries of the second-moment matrix account for errors that reinforce or offset one another.

\paragraph{Effect on the closed-loop trajectory.}
In a linear approximation about a reference trajectory, let $z'_j$ denote the deviation of the physical state and write $z'_{j+1}=A_j z'_j+D_j\eta_j$. The matrix $A_j$ incorporates feedback, and $D_j$ maps the feature error into the next state. Define the state transition matrix $\Phi(n,j)=A_{n-1}\cdots A_j$ for $n>j$ and $\Phi(j,j)=I$. Repeated substitution yields
\begin{equation}
 z'_n=\Phi(n,0)z'_0+\sum_{j=0}^{n-1}\Phi(n,j+1)D_j\eta_j .
 \label{eq:response}
\end{equation}
For $n=1$, this expression reduces to the one-step dynamics. For $n=2$, the first error is multiplied by $A_1D_0$ and the second by $D_1$. For the induction step, multiplying~\eqref{eq:response} by $A_n$ replaces each $\Phi(n,j)$ with $\Phi(n+1,j)$. Adding $D_n\eta_n=\Phi(n+1,n+1)D_n\eta_n$ supplies the last summand, proving the expression for $n+1$.

A reply for scan $s$ can first affect the error term with $j=s+L$ and hence the state at $s+L+1$. The vehicle has already executed the intervening commands. The value of a request thus depends on the time remaining for the correction to influence the trajectory. Bounding the largest deviation over a lap requires accounting for the full sequence of errors and their propagation through the feedback dynamics.

\section{Scheduling Remote Computation in Cloud Robotics}\label{sec:robotics}

The analysis in Section~\ref{sec:correction} identifies a condition under which a delayed estimate improves perception. The scheduler, however, must decide whether to initiate remote computation \emph{before} the relevant estimation errors are known. This separation between the time of a request and the time at which its value becomes apparent is fundamental to cloud robotics. This section examines how existing systems allocate computation between a robot and a server, what information the robot retains during communication, and which decisions a delayed result can still influence. These distinctions explain why the scheduling policies proposed in this paper use both the change in perception and the response of the local controller.

\subsection{The useful lifetime of remote information}

Cloud robotics enables a robot to retrieve object models from large repositories, evaluate candidate motions on remote processors, learn from the experience of other robots and obtain human assistance in unfamiliar situations~\cite{kehoe2015cloud}. The time for which a result remains useful varies considerably among these applications. The outcome of a grasp may inform the behavior of another robot on a subsequent day. A motion plan may remain useful for several seconds. An estimate of the clearance from a moving obstacle may become obsolete within one control period.

The distinction is particularly relevant when comparing manipulation and autonomous driving. If a cup and the camera observing it remain stationary, a manipulator can defer the grasp until it receives a recognition result. A vehicle entering a turn must continue to steer during the same interval. Even an exact estimate of the vehicle's heading at the entrance to the turn may arrive after the vehicle has begun to straighten its trajectory. The ability of the robot to continue operating locally, and the conditions under which it can still use the reply, therefore determine the consequences of communication delay.

The term \emph{edge} also depends on the system boundary. For a network operator, a server at a nearby base station may constitute an edge resource~\cite{cao2021survey}. In this paper, the edge is the computer on board the robot. We use the term \emph{cloud} for a remote inference service, whether it runs on a trackside server or in a distant data center. Both placements can be represented by the delay model of Section~\ref{sec:feedback}. Comparing them in a deployment requires measuring the entire path from observation to actuation.

\paragraph{Object recognition and grasp selection.}
In a cloud-assisted grasping system implemented on a PR2 robot, a remote recognition service processes a camera image. A successful match provides access to geometric models and candidate grasps. The robot combines this information with local depth measurements to estimate the object pose and select a grasp. It may reject the grasp if confidence is insufficient~\cite{kehoe2013grasping}. If the cup moves during the exchange, its geometric model and the set of candidate grasps can remain valid. The relative pose of the gripper and the cup must be estimated again. Thus the same reply can contain information with different useful lifetimes.

\paragraph{Local tracking and remote mapping.}
In simultaneous localization and mapping (SLAM), the robot estimates its pose while constructing a map of its environment. In C$^2$TAM, a local process tracks the camera and sends selected images, or keyframes, to a remote mapping service. The service optimizes and stores the map and can merge it with other maps. In one experiment, transferring the additional map data after a merge required approximately five seconds. Tracking continued because the existing local map covered the region in which the camera was moving~\cite{riazuelo2014c2tam}. If the camera had entered an unmapped region, the same communication delay could have interrupted tracking. The relevant measure of the adequacy of local information in this case is its spatial coverage.

\paragraph{Local estimation with delayed corrections.}
In the architecture studied in this paper, the vehicle estimates each required quantity on board at every sampling instant. It can therefore continue issuing steering and speed commands while the cloud processes scan $s$. On reception, the difference $f^C_s-f^E_s$ measures the discrepancy between the two estimators on a common input. Its usefulness depends on the persistence of the local error, as shown in~\eqref{eq:drift}. For example, a local bias in estimating the distance to a continuous wall may persist across many scans. At an opening in the wall, the two DNNs may interpret the geometry differently, invalidating an earlier correction even when the reply satisfies its timing requirement.

\begin{table}[htb]
\centering
\caption{Dependence of a cloud result on the current state of the robot. The last column identifies the physical condition that determines whether the result remains applicable.}
\label{tab:robot-services}
\small
\setlength{\tabcolsep}{4pt}
\renewcommand{\arraystretch}{1.12}
\begin{tabularx}{\linewidth}{@{}>{\raggedright\arraybackslash}p{.22\linewidth}
  >{\raggedright\arraybackslash}X >{\raggedright\arraybackslash}X@{}}
\toprule
Task & Remote contribution & Condition for use \\
\midrule
Grasping~\cite{kehoe2013grasping} & Object model and candidate grasps & The current pose permits the selected grasp. \\
\addlinespace
Visual SLAM~\cite{riazuelo2014c2tam} & An optimized or merged map & The available map covers the current camera view sufficiently for localization. \\
\addlinespace
Vehicle control in this paper & A second estimate of the corridor observed at step $s$ & The discrepancy at $s$ remains informative about the current estimation error. \\
\bottomrule
\end{tabularx}
\end{table}

Table~\ref{tab:robot-services} identifies two requirements for allocating computation to a server. First, the robot needs sufficient local information to perform the actions required before the next reply. Second, it needs a way to associate the reply with the state or observation to which it applies. In the vehicle, retaining the source index $s$ allows the controller to compare $f^C_s$ with $f^E_s$. Subtracting $f^E_k$ directly from $f^C_s$ would conflate estimator disagreement with the physical change between steps $s$ and $k$.

\subsection{Offloading, model selection and scheduling supplementary inference}

The consequences of omitting a request depend on which computation the robot offloads. In split inference, an onboard processor executes the first layers of a DNN and transmits their activations to a server that executes the remaining layers~\cite{kang2017neurosurgeon}. If only the server contains the output layers, loss of connectivity prevents completion of that prediction. An early exit can provide an intermediate prediction locally~\cite{matsubara2022split}. In our formulation the complete local estimator executes on every scan. The vehicle computes a new $u_k$ even when $q_k=0$, and the local controller retains responsibility for actuation when $q_k=1$.

\paragraph{Timing of the control inputs.}
Two complete estimators can also support different control laws. One formulation holds the preceding input until the local result becomes available, applies an input derived from the local estimate and subsequently applies one derived from the cloud estimate, all within a single sampling period~\cite{zhu2025controllers}. In the system considered here, the cloud delay spans $L$ control periods. The vehicle makes a sequence of local decisions before the reply becomes available and then incorporates the reply through feature correction and fusion. The intervening inputs determine the state at which the correction is first used. The time spent under each input within the original sampling period is therefore insufficient to characterize its effect.

\paragraph{Selecting a prediction under a communication budget.}
A sequential formulation of robot offloading offers four actions at each decision instant. The robot may reuse its preceding local prediction, reuse a stored cloud prediction, run the local model on the current input or query the cloud. The state includes the input features, stored predictions, their ages, the remaining query budget and the time remaining in the decision horizon. A learned policy balances prediction loss against computation and communication costs. The formulation evaluates decisions on input streams that are independent of the chosen actions~\cite{chinchali2019offloading}.

Two aspects of this comparison are important for feedback control. First, the present scheduler decides whether to supplement the prediction that the robot has already used. Issuing a request can preclude sending a more informative scan during the next $L-1$ steps. Second, the control action changes the subsequent observations. In particular, a small correction to the steering angle can change the part of the corridor observed on the next scan. This dependence motivates using the trajectory generated by each policy as the basis for its evaluation.

\paragraph{Selecting a sequence of perception models.}
Another approach chooses a sequence of models by balancing inference time against the cost of controlling a linear system over multiple steps. The analysis accounts for the variance of the estimates and has been evaluated in a simulation of a drone landing under visual guidance~\cite{ghosh2022dynamicselection}. The time at which an estimation error occurs likewise matters in vehicle control, as the factors multiplying the errors in~\eqref{eq:response} demonstrate. In our setting the model pair is fixed. SRP and SRP-o use changes in the local estimates and in the commands to schedule a delayed second estimate without solving a multistep model-selection problem at each sample. The scheduler can thus operate without a model of future control costs. Its score provides an indication of the relevance of an observation but cannot quantify the expected improvement in control performance.

\subsection{Message size and the first control update affected by a reply}

Communication and machine inference can be designed jointly by training an encoder to preserve the information needed by a pretrained model. Applications include terrain classification and neural motion planning~\cite{nakanoya2021codesign}. In the vehicle studied here, the corresponding objective would be to preserve the estimates of corridor geometry used for steering. An encoder changes the number of bits per request, whereas the scheduler selects which scans to transmit. The two choices interact because the benefit of a smaller message depends on whether it allows the controller to use the reply earlier.

Suppose a request is issued on a control boundary and the subsequent processing stages execute sequentially. Let $b$ be the number of uploaded bits, $r$ the effective transmission rate in bits per second, $t_{\rm enc}$ the local encoding time and $t_{\rm rest}$ the time for all remaining operations, including queueing, server computation and the return path. Assume that the controller reads available replies every $T$ seconds, including any reply that arrives exactly at a read. The earliest control step at which the reply can be used is
\begin{equation}
 s+\left\lceil\frac{t_{\rm enc}+b/r+t_{\rm rest}}{T}\right\rceil .
 \label{eq:robot-release}
\end{equation}
To derive~\eqref{eq:robot-release}, observe that at step $s+j$ the elapsed time is $jT$. The first permissible $j$ is the smallest integer satisfying $jT\ge t_{\rm enc}+b/r+t_{\rm rest}$. This gives the ceiling in the expression. The calculation assumes that encoding does not delay the local control loop and that the controller can use the reply at the first eligible read.

For example, let $T=10$\,ms, $r=2$\,Mbit/s and $t_{\rm rest}=13$\,ms. Transmitting $4{,}000$ bytes without encoding requires $32{,}000/(2\times10^6)$ seconds, or $16$\,ms. The total delay is $29$\,ms, so the first use occurs at $s+3$. Suppose $2$\,ms of encoding reduces the message to $1{,}000$ bytes. The delay decreases to $2+4+13=19$\,ms and the first use advances to $s+2$. An additional $4$\,ms of queueing in both cases increases the respective delays to $33$ and $23$\,ms. Even the compressed message then misses the update at $s+2$. Conversely, a reduction from $19$ to $15$\,ms leaves the first use unchanged. The example illustrates the interaction between communication time and sampling. In Section~\ref{sec:evaluation} we specify the delay directly in simulation steps.

\subsection{Interaction among concurrent requests}

A service that processes inference requests from multiple robots must allocate them to available servers. Server placement and load balancing affect the response times of tasks such as recognition and grasp planning~\cite{tanwani2020rilaas}. The robot decides whether an observation warrants a request, and the service decides where and when to execute that request. For a fleet, the latter decision affects the delays experienced by other robots as well.

Consider two vehicles, each submitting one request every $100$\,ms to a single server. Assume that each request requires $25$\,ms of exclusive service and that network delays are negligible. If the arrivals alternate at intervals of $50$\,ms, both vehicles receive their results after $25$\,ms. If the requests arrive simultaneously at the beginning of each interval, the two response times are $25$ and $50$\,ms. With a deadline of $40$\,ms, half the requests miss their deadlines in the second case. The server utilization is $2(25)/100=0.5$ in both cases. Vehicles following the same route may encounter a demanding bend at approximately the same time. A fleet-level assessment of a policy that responds to such maneuvers must therefore account for the joint timing of requests as well as the average rate per vehicle.

\subsection{Lost replies and local control during an outage}

Under fixed delay and reliable delivery, a scheduler that admits only one outstanding request can release the request slot upon reception of the reply. If a request or its reply is lost and no timeout is provided, the same rule can block all subsequent requests even after connectivity is restored. A deployment requires a timeout, a mechanism for identifying late replies and a criterion for retiring a stored correction. For example, a robot can use source indices to discard a reply if it has already incorporated a newer observation. This check prevents a return to older data but cannot establish the accuracy of the newer estimate.

Local execution ensures that the controller continues to issue commands during an outage. A separate analysis is needed to establish that those commands keep the vehicle within the admissible region. In networked robotics, probabilistic verification has been used to construct a run-time monitor that restricts the set of actions under delayed observations and explicit assumptions on the latency distribution or bounds~\cite{narasimhan2024safe}. For our vehicle, such a monitor would need to assess both the commanded steering angle and speed, including the effect of any retained correction. If an intervention is required before the earliest possible reply, the vehicle must initiate it using locally available information.

These comparisons delineate the role of the proposed policies. A simultaneous change in perception and control provides evidence that a new observation is relevant to the current maneuver. SRP and SRP-o use this evidence to schedule supplementary inference. The accuracy of the eventual correction, the response time of the service and the admissibility of intervening commands remain separate properties of the closed-loop system.

\section{Tracking Performance and Cloud Request Cost}\label{sec:metrics}

The two policies proposed in this paper, the Shift-Response Policy (SRP) and its variant SRP-o, schedule supplementary cloud inference while the local controller continues to execute at every sampling instant. To assess whether a policy allocates requests effectively, we must evaluate both the communication it requires and the trajectory that results from its decisions. A small request count can reflect premature termination following a collision. A small average tracking error can conceal a large excursion, and a reduction in speed can improve tracking at the expense of lap completion.

This section defines the measures used to compare SRP and SRP-o with the reference policies of Section~\ref{sec:alternatives}. We distinguish peak deviations from average tracking error, specify how to account for failed runs and relate the fraction of control steps with a request to bandwidth and monetary cost. These measures define the tradeoffs evaluated in Section~\ref{sec:evaluation} after the two proposed policies are developed in Section~\ref{sec:shift}.

\subsection{Tracking error, clearance and lap completion}

Let $N$ denote the number of control updates executed in an episode. The signed cross-track error (CTE) $y_k$ is the lateral displacement of a vehicle reference point from the track centerline at the corresponding position along the circuit. This quantity measures the actual trajectory. The variable $y_k^{\rm target}$ in~\eqref{eq:target} specifies the lateral offset of a target in the vehicle frame. We use the maximum absolute deviation and the root mean square error (RMSE) of the actual trajectory,
\begin{equation}
 M_N=\max_{0\le k<N}|y_k|,\qquad
 E_N^{\rm rms}=\sqrt{\frac{1}{N}\sum_{k=0}^{N-1}y_k^2}.
 \label{eq:tracking}
\end{equation}
At least one summand equals $M_N^2$, and every summand is bounded above by $M_N^2$. It follows that $M_N^2\le\sum_k y_k^2\le N M_N^2$. Division by $N$ and extraction of the square root give $M_N/\sqrt N\le E_N^{\rm rms}\le M_N$. The lower bound is attained when all but one error are zero, and the upper bound when the error magnitude is constant.

For example, a deviation of 30\,cm at one of 100 steps and zero deviation at every other step gives an RMSE of $30/\sqrt{100}=3$\,cm. A constant offset of 4\,cm gives an RMSE and a peak deviation of 4\,cm. Ranking these trajectories by RMSE alone would favor the first trajectory despite its substantially larger peak deviation.

Let $m_k$ be the minimum clearance between the vehicle and a wall at step $k$. The minimum over an entire lap, $\min_k m_k$, also reflects the track width and vehicle geometry. For a vehicle aligned with a straight corridor of width $w_k$, the distance from its center to the nearer wall is $w_k/2-|y_k|$. Subtracting the vehicle half-width $b_{\rm car}$ gives a clearance of $w_k/2-|y_k|-b_{\rm car}$. At a 50\,cm offset and a 15\,cm half-width, the clearance is 35\,cm on a 2\,m track and only 5\,cm on a 1.4\,m track. A more complete collision test must account for yaw, corners and the region swept by the vehicle footprint. Positive clearance at each sampled instant alone cannot exclude contact between samples.

For $J$ episodes, let $c_j$ and $t_j$ be indicators of collision and termination at the simulation step limit, respectively. The collision rate is $\sum_j c_j/J$ and the step-cap rate is $\sum_j t_j/J$. A high step-cap rate can indicate insufficient progress even when the vehicle remains close to the centerline. Since tracking errors can remain small up to the termination of a failed episode, comparisons should specify the failure outcomes and the treatment of incomplete laps.

\paragraph{Aggregation of peak deviations.}
Let $M_{ij}$ denote the maximum absolute CTE in trial $j$ on circuit $i$. With $J_i$ trials on each of $K$ circuits, an equal-circuit average is
\begin{equation}
     \overline M=\frac{1}{K}\sum_{i=1}^{K}
           \left(\frac{1}{J_i}\sum_{j=1}^{J_i} M_{ij}\right).
 \label{eq:meanmax}
\end{equation}
Equation~\eqref{eq:meanmax} first averages the per-episode maxima on each circuit and then assigns equal weight to each circuit. Giving equal weight to every trial instead can change the result when the trial counts differ. Neither aggregation determines the largest observed deviation $\max_{i,j}M_{ij}$. In the figures in Section~\ref{sec:evaluation}, Max CTE denotes a mean of maxima across the evaluation maps. This statistic provides an empirical measure of peak tracking error, with no implied bound on an unseen trajectory.

\subsection{Cloud-call rate, bandwidth and request charges}

We count a request at issuance, including any request whose reply arrives after the episode ends. Using the binary decision $q_k$ defined in Section~\ref{sec:feedback}, the number of calls and the cloud-call rate (CCR) over $N$ steps are
\begin{equation}
    Q_N=\sum_{k=0}^{N-1}q_k,\qquad \rho_N=\frac{Q_N}{N}.
    \label{eq:ccr}
\end{equation}
The tables express $\rho_N$ as a percentage. At a fixed control frequency $f_{\rm ctrl}=1/T$, the $N$ steps span $N/f_{\rm ctrl}$ seconds. Dividing $Q_N$ by this duration gives $f_{\rm ctrl}\rho_N$ calls per second. If each request uploads $b_{\rm up}$ bits and each response downloads $b_{\rm down}$ bits, the mean communication rate over a long interval with reliable delivery is
\[
     f_{\rm ctrl}\rho_N(b_{\rm up}+b_{\rm down})\quad\text{bits per second}.
\]
The proportionality between transferred bytes and CCR across policies assumes common payload sizes and overheads. For variable message sizes, the total must account for the bytes in each actual transmission, including retries. Even when message sizes are fixed, the mean bit rate alone does not determine the queue capacity needed to absorb bursts.

For $H$ hours of operation per day and $D$ days per month, the vehicle operates for $3600HD$ seconds. Under method $m$, let $\rho_m$ be the expected fraction of control steps with a request during these hours. With a constant charge of $\kappa_{\rm req}$ dollars per request, the expected monthly number of requests and the associated charge are
\begin{equation}
 N_m=3600HD f_{\rm ctrl}\rho_m,\qquad C_m^{\rm req}=\kappa_{\rm req}N_m .
 \label{eq:monthly}
\end{equation}
The expression for $N_m$ follows from linearity of expectation applied to the sum of the binary decisions, irrespective of dependence between calls. When estimating $\rho_m$ from laps of unequal duration, the fraction over all control steps weights each lap in proportion to its duration at fixed $T$. An unweighted average of lap fractions can therefore give a different projection.

\paragraph{Illustrative monthly request charges.}
We use a unit rate of \$0.20 per million requests, equivalent to $\kappa_{\rm req}=2\times 10^{-7}$ dollars per request~\cite{aws_lambda_pricing}. For $f_{\rm ctrl}=10$\,Hz, $H=8$ and $D=30$, the monthly number of control steps is 8,640,000. Issuing one request per step incurs a charge of \$1.728. For a CCR of $4.367\%$, the corresponding fraction is $4.367/100=0.04367$. The expected number of requests is $8{,}640{,}000(0.04367)=377{,}308.8$, giving a charge of approximately \$0.0755. Table~\ref{tab:cost} applies~\eqref{eq:monthly} to selected rates from Section~\ref{sec:evaluation}. The assumed operating frequency serves only to illustrate the conversion to monthly usage and is independent of the simulation time step.

\begin{table}[tb]
\centering
\caption{Illustrative monthly usage for one vehicle operating at 10\,Hz for eight hours per day and 30 days per month. Request counts are rounded after applying the measured CCR. Charges include only the linear request term, before any allowances.}
\label{tab:cost}
\small
\begin{tabular*}{.94\linewidth}{@{\extracolsep{\fill}}lrrr@{}}
\toprule
Policy & CCR (\%) & Requests per month & Charge (USD)\\
\midrule
Always call & 100.000 & 8,640,000 & 1.7280\\
Monte Carlo dropout & 15.857 & 1,370,045 & 0.2740\\
Period 15 & 6.670 & 576,288 & 0.1153\\
SRP & 4.367 & 377,309 & 0.0755\\
SRP-o & 4.289 & 370,570 & 0.0741\\
\bottomrule
\end{tabular*}
\end{table}

For $F$ identical vehicles with the same operating schedule and a constant unit price, the fleet incurs a charge of $F C_m^{\rm req}$. Comparing two policies $a$ and $b$ with $\rho_b>0$ under these assumptions, the fractional saving is $1-C_a^{\rm req}/C_b^{\rm req}=1-\rho_a/\rho_b$. Execution duration, memory, accelerators, networking, retries, provisioned capacity and free usage allowances can all affect the actual charge. The calculation isolates the request component and makes no assumption about the platform executing the cloud DNN. Estimating total deployment cost requires a model of the remaining components.

\subsection{Operating points and performance objectives}

A design objective is to minimize the mean of lap maxima subject to a request budget $\rho_{\rm budget}$ and explicit limits on the rates of collision and incomplete laps. A complementary formulation minimizes the request rate subject to a tracking requirement. The proposed policies provide operating points for these comparisons. In particular, their parameters affect when the scheduler initiates remote inference and therefore influence both the request rate and the measured deviations.

For a specified set of quantities to be minimized, an operating point \emph{dominates} another if it is no worse in any quantity and strictly better in at least one. Lower CCR and lower mean Max CTE establish dominance for those two measures. If the same operating point has a higher RMSE, dominance no longer holds when all three measures are considered. The empirical comparison identifies nondominated points among the evaluated configurations. Establishing optimality over all admissible schedules would require an additional argument.

\section{Reference Policies for Requesting Cloud Inference}\label{sec:alternatives}

The purpose of the reference policies is to distinguish the effect of selecting particular observations for remote inference from the effect of changing the frequency of requests. Each policy specifies a criterion for requesting a cloud estimate. A separate admission rule determines whether a request can be transmitted, and a refresh rule may impose an upper bound on the interval between requests. All three choices affect the call rate and the age of the information used for feedback.

We first analyze policies for which the service can accept a request at every step, including steps on which earlier requests remain outstanding. This assumption permits direct comparison of the age distributions induced by periodic and randomized schedules. Section~\ref{sec:shift} derives the corresponding timing constraints for the proposed SRP and SRP-o policies, both of which allow at most one outstanding request.

\subsection{Periodic requests and limiting cases}

The always-call and never-call policies set $q_k=1$ and $q_k=0$, respectively, at every step. They attain the upper and lower limits of the cloud-call rate (CCR). Tracking errors need not attain their extrema under either policy. In particular, repeated application of an outdated correction can increase the tracking error relative to operation with the edge estimate alone, as the error decomposition in Section~\ref{sec:correction} illustrates.

A periodic scheduler issues requests at $0,P,2P,\ldots$ for a positive integer period $P$. Over the $N$ control steps indexed from $0$ through $N-1$, the last request occurs at $P\lfloor(N-1)/P\rfloor$. Counting the request at step zero gives
\begin{equation}
 Q_N=1+\left\lfloor\frac{N-1}{P}\right\rfloor
     =\left\lceil \frac{N}{P}\right\rceil,\qquad
 \lim_{N\to\infty}\rho_N=1/P .
 \label{eq:periodic}
\end{equation}
Changing the initial phase by fewer than $P$ steps can change the total count by one. Under reliable delivery with fixed delay $L$, replies to requests issued from step zero arrive at $L,L+P,\ldots$. Over each complete cycle after the first reception, the source age assumes the values $L,L+1,\ldots,L+P-1$ once each. Their arithmetic mean is $L+(P-1)/2$. For $P=15$ and $L=20$, the mean age is 27 steps. Each new request precedes reception of the previous reply by five steps, so this operating point requires overlapping requests.

\subsection{Independent and guarded Bernoulli requests}

The independent Bernoulli policy draws a fresh uniform random variable on $[0,1)$ at every step and issues a request if its value is less than $p$. Since $q_k^2=q_k$, each decision has mean $p$ and variance $p-p^2=p(1-p)$. By~\eqref{eq:ccr}, $\rho_N$ is the sample mean of these decisions. For a fixed horizon $N$, independence eliminates the cross-covariances, giving $\mathbb E[\rho_N]=p$ and $\operatorname{Var}(\rho_N)=p(1-p)/N$. A separate analysis is required when earlier decisions affect the termination time of an episode.

For $0<p\le 1$, let $G$ denote the number of steps between successive requests. A gap of $g\geq1$ steps consists of $g-1$ consecutive steps without a request followed by a request. Independence therefore yields
\begin{equation}
 \Pr(G=g)=(1-p)^{g-1}p,\quad
 \Pr(G>g)=(1-p)^g,\quad
 \mathbb E[G]=\sum_{j=0}^\infty(1-p)^j=\frac{1}{p}.
 \label{eq:geometric}
\end{equation}
The expectation follows by writing a gap of length $g$ as the sum of one unit for each integer $j$ from 0 through $g-1$. Taking expectations gives $\mathbb E[G]=\sum_{j\geq0}\Pr(G>j)$, and summing the geometric series gives $1/p$.

Two policies with the same mean gap can yield different mean source ages. Under reliable delivery with fixed delay, the arrival sequence is the request sequence shifted by $L$ steps. In steady operation, the time $h_k$ since reception is at least $j$ steps if there has been no arrival in the most recent $j$ steps, including step $k$. This event has probability $(1-p)^j$. Applying the same summation argument gives $\mathbb E[h_k]=\sum_{j\geq1}(1-p)^j=(1-p)/p$. Equation~\eqref{eq:age} then gives a mean source age of $20+14=34$ steps at $p=1/15$ and $L=20$, seven steps greater than under period 15. The difference arises because a randomly selected observation time is more likely to fall in a long gap than in a short one.

\paragraph{Bounding the number of consecutive skips.}
The guarded Bernoulli policy permits at most $m$ consecutive skips after a request, where $m$ is a nonnegative integer. If the first $m$ trials all result in skips, the policy issues a request on the following step. The resulting gap is $G_m=\min(G,m+1)$. For $p>0$, truncating the sum in~\eqref{eq:geometric} at $j=m$ gives the mean gap and hence the limiting request fraction,
\begin{equation}
  \mathbb E[G_m]=\sum_{j=0}^{m}(1-p)^j
       =\frac{1-(1-p)^{m+1}}{p},\qquad
  \rho_{\rm guard}=\frac{p}{1-(1-p)^{m+1}} .
  \label{eq:guard}
\end{equation}
Each cycle ends with exactly one request. As the number of cycles increases, the sample mean of their independent lengths converges to $\mathbb E[G_m]$, so the long-run request fraction is its reciprocal. At $p=0$ the guard alone initiates one request every $m+1$ steps. For $p=0.4$ and $m=5$, the long-run fraction is $0.4/(1-0.6^6)\simeq41.96\%$. Forced requests account for the excess over the nominal probability of $40\%$. This guard bounds the interval between requests. Bounding the interval between useful corrections additionally requires assumptions about processing, delivery and acceptance of the replies.

\subsection{Deviation and predictive uncertainty as request criteria}

A deterministic threshold policy issues a request whenever a scalar deviation $d_k^{\rm dev}$ exceeds a prescribed level $\theta$. For illustration, consider the magnitude of the estimated lateral offset, $|d_k^{E,\rm left}-w_k^E/2|$. This criterion produces repeated requests while the estimated offset remains large. It can also fail to initiate a request when a vehicle on the centerline is oriented toward a wall. The example illustrates the information available to a scalar criterion. Reproducing the particular rate in Section~\ref{sec:evaluation} would require the exact deviation function and threshold, which are unspecified for that operating point.

\paragraph{Uncertainty estimated by Monte Carlo dropout.}
The Bayesian neural network (BNN) baseline uses the dispersion of local predictions conditioned on a single observation. We approximate this dispersion by retaining dropout during inference and sampling a new random mask for the units subject to dropout on each forward pass~\cite{gal2016dropout}. For a fixed scan, $J\ge2$ passes yield the prediction vectors $F^{(1)},\ldots,F^{(J)}$. The sample mean and variance of component $i$ are
\begin{equation}
   \bar F_i=\frac{1}{J}\sum_{j=1}^J F_i^{(j)},\qquad
   s_i^2=\frac{1}{J-1}\sum_{j=1}^J(F_i^{(j)}-\bar F_i)^2.
 \label{eq:mc}
\end{equation}
The denominator $J-1$ accounts for the degree of freedom lost when estimating the mean, since the $J$ residuals sum to zero. Independent masks provide a measure of variation under the dropout model. A systematic error common to all sampled networks can persist even when $s_i$ is small.

A scalar uncertainty measure $U_k$ can be obtained, for example, by dividing each $s_i$ by a reference scale in its own units and taking the root mean square of the resulting dimensionless values. A fixed logistic rule maps the uncertainty measure to a request probability,
\begin{equation}
       p_k^{\rm BNN}=\frac{1}{1+\exp[-\gamma(U_k-\theta_U)]},\qquad \gamma>0 .
 \label{eq:logistic}
\end{equation}
At $U_k=\theta_U$, the exponential equals one and the probability is $1/2$. Differentiation with respect to $U_k$ gives $\gamma p_k^{\rm BNN}(1-p_k^{\rm BNN})$, so the slope at the midpoint is $\gamma/4$. For example, three predicted distances of $0.8$, $0.9$ and $1.0$\,m have mean $0.9$\,m and sample standard deviation $0.1$\,m. Taking this single standard deviation in meters as $U_k$, with $\theta_U=0.08$\,m and $\gamma=20$ per meter, gives $p_k^{\rm BNN}=1/(1+\exp(-0.4))\simeq0.599$. This numerical example and the multicomponent aggregation above illustrate the mapping. The evaluation uses a fixed logistic rule selected on the training circuits. Its full calibration and the number of forward passes are required for exact replication and are unspecified here.

Repeated forward passes incur computation even for observations that generate no cloud request. The proposed SRP and SRP-o policies use temporal changes in successive local estimates and commands, both of which are available from the control loop. The distinction between temporal change and predictive dispersion is significant. A familiar bend can produce rapid changes in the estimated geometry with little dispersion across masks, whereas an unfamiliar stationary scene can produce substantial dispersion with little temporal change.

\section{Scheduling Cloud Requests with the Shift-Response Policy}\label{sec:shift}

We propose two policies for scheduling cloud inference in a feedback loop. Both use the change in the local perception output and the change in the control command to assess the current observation. The Shift-Response Policy (SRP) normalizes the two increments componentwise, combines their magnitudes multiplicatively and compares the product with its recent mean. The second policy, SRP-o, evaluates the current observation using normalization statistics computed through the preceding step. Both policies combine this assessment with an admission rule that limits the number of outstanding requests and a guard that limits the interval between updates.

The role of the control response follows from the geometry in~\eqref{eq:target}. Consider a symmetric increase of 20\,cm in the track width. For a centered vehicle, the distance to the left wall increases by 10\,cm. The corresponding change in the lateral term is $0.10-0.20/2=0$\,m. With accurate estimates, constant heading error and look-ahead, and unchanged speed demand, the feature vector changes but the command remains constant. A policy based solely on the magnitude of the feature change could request a new estimate in this case. Both proposed policies assign zero score to this change, leaving only the mandatory request rules applicable.

\subsection{Temporal increments and componentwise normalization}

The scheduler observes the three-dimensional edge estimate $f^E_k$ and the two-dimensional command $u_k$ issued at step $k$. For $k\geq1$ we define the increments
\begin{equation}
       \Delta f_k=f^E_k-f^E_{k-1},\qquad
       \Delta u_k=u_k-u_{k-1}.
       \label{eq:increments}
\end{equation}
Computing $\Delta f_k$ from the edge estimates prevents the arrival of a correction from directly introducing a jump in the measured feature sequence. In contrast, $u_k$ is the command computed from the fused estimates and issued to the vehicle. Its increment captures the change in steering and speed, including any effect of a newly received correction. A change in $u_k$ can therefore have several causes. The product of the two signals measures their coincidence without assigning causality to a particular observation.

Direct addition of squared increments in meters, radians and meters per second would make the request decision dependent on the units of measurement. We therefore maintain a scale for each component. Let $H_L=\max(2,L)$ and $\beta=1-1/H_L$. The recursions for the two scale vectors are
\begin{align}
 \sigma^f_k&=\beta\sigma^f_{k-1}+(1-\beta)|\Delta f_k|,\label{eq:fs}\\
 \sigma^u_k&=\beta\sigma^u_{k-1}+(1-\beta)|\Delta u_k|.\label{eq:us}
\end{align}
All absolute values and scalar multiplications in these updates act componentwise. The vectors $\sigma^f_k$ and $\sigma^u_k$ contain exponentially weighted means of absolute increments. Their interpretation differs from a standard deviation or a measure of estimation error. For instance, even a large constant heading bias cancels in successive differences and can coexist with a small running scale.

\paragraph{Dependence of the normalization interval on delay.}
For a single feature component, abbreviate $x_k=|\Delta f_{k,i}|$ and $\sigma_k=\sigma^f_{k,i}$. Repeated substitution in~\eqref{eq:fs} yields
\begin{equation}
      \sigma_k=\beta^k\sigma_0+
              (1-\beta)\sum_{j=1}^k\beta^{k-j}x_j.
      \label{eq:ema}
\end{equation}
The sample weights sum to $(1-\beta)\sum_{i=0}^{k-1}\beta^i=1-\beta^k$. Since the coefficient of $\sigma_0$ is $\beta^k$, the result is a convex combination of the initial scale and the observed magnitudes. If $x_j=x$ for every $j\ge1$, the difference from the limiting scale satisfies $\sigma_k-x=\beta^k(\sigma_0-x)$. At $L=20$, $\beta=0.95$, so the current observation receives weight $0.05$ and the fraction of the initial difference remaining after one cloud delay is $0.95^{20}\simeq0.358$. Solving $\beta^k=1/2$ gives a half-life of $\log(1/2)/\log(0.95)\simeq13.5$ steps. This choice of $\beta$ adjusts the normalization interval to the cloud delay. It also implies that varying $L$ in Section~\ref{sec:evaluation} changes both the time to reception and the weighting of past observations.

\subsection{Joint feature and command score and request probability}

For a vector $v$ of $d$ increments and a vector $\sigma$ of $d$ nonnegative scales, we define the root mean square of the normalized increments as
\begin{equation}
       \mathcal N_d(v,\sigma)=
       \sqrt{\frac{1}{d}\sum_{i=1}^{d}
           \left(\frac{v_i}{\sigma_i+\varepsilon_i}\right)^2}.
       \label{eq:norm}
\end{equation}
Each positive constant $\varepsilon_i$ prevents division by zero and has the same units as $v_i$. A common small $\varepsilon$ suffices when all coordinates have already been normalized to comparable units. Multiplying one increment, its running scale and its $\varepsilon_i$ by the same positive factor leaves the ratio unchanged. The division by $d$ permits comparison across vectors of different dimensions. In particular, if every normalized component has magnitude one, then $\mathcal N_d=1$ for any $d$.

SRP incorporates the current increments in~\eqref{eq:fs} and~\eqref{eq:us} before evaluating the feature shift $I_k$, the command response $E_k$ and their product $S_k$,
\begin{align}
 I_k&=\mathcal N_3(\Delta f_k,\sigma^f_k),&
 E_k&=\mathcal N_2(\Delta u_k,\sigma^u_k),&
 S_k&=I_k E_k .\label{eq:product}
\end{align}
The product in~\eqref{eq:product} gives a zero score whenever either increment vector vanishes. A given score can nevertheless arise from substantially different combinations of the two factors. For example, $I_k=E_k=2$ and $(I_k,E_k)=(8,1/2)$ both give $S_k=4$. Multiplication thus favors simultaneous changes without requiring each factor to exceed a separate threshold. Squaring the normalized components also removes directional information. A correction toward the centerline can produce the same score as a deviation away from it.

The typical value of $S_k$ can vary across maneuvers. To evaluate the joint change relative to recent operation, SRP maintains an exponentially weighted scalar baseline $B_k$ and computes the ratio $R_k$ as follows.
\begin{equation}
       B_k=\beta B_{k-1}+(1-\beta)S_k,\qquad
       R_k=\frac{S_k}{B_k+\varepsilon_B}.
       \label{eq:ratio}
\end{equation}
The score and its baseline are dimensionless. Under a constant positive score $S$, the baseline converges to $S$ and $R_k$ converges to $S/(S+\varepsilon_B)$, which is close to one when the positive constant $\varepsilon_B$ is small relative to $S$. As a result, a sustained turn with nearly constant activity can generate fewer discretionary requests than its entry and exit, where the measured activity can change abruptly.

For a sensitivity parameter $\tau>0$, a step eligible for a discretionary request has probability
\begin{equation}
 p_k=\operatorname{clip}\left(\frac{R_k-1}{\tau},0,1\right)
  =\begin{cases}
       0, & R_k\le 1,\\
       (R_k-1)/\tau, & 1<R_k<1+\tau,\\
       1, & R_k\ge 1+\tau .
    \end{cases}
 \label{eq:ramp}
\end{equation}
The clipping operation maps all values below zero to zero and all values above one to one. The intermediate segment begins at $R_k=1$ and has slope $1/\tau$. At $\tau=1.5$, the ratios $1$, $1.75$ and $2.5$ give respective probabilities $0$, $1/2$ and $1$. Increasing $\tau$ can only reduce or preserve $p_k$ for a \emph{fixed} value of $R_k$. Over a lap, however, a change in the current decision may affect the subsequent trajectory, the scores and the availability of later request opportunities. Monotonicity of the pointwise mapping alone is therefore insufficient to establish monotonicity of the measured CCR.

\subsection{SRP-o and the order of statistical updates}

In SRP an increment that exceeds its previous scale increases the denominator used to normalize that same increment. A similar dependence arises because the current score contributes to $B_k$ before $R_k$ is evaluated. We introduce SRP-o to separate the assessment of the current observation from the update of its reference statistics. Given the statistics available at the end of step $k-1$, SRP-o computes
\begin{align}
 I_k^{o}&=\mathcal N_3(\Delta f_k,\sigma^f_{k-1}),&
 E_k^{o}&=\mathcal N_2(\Delta u_k,\sigma^u_{k-1}), \notag\\
 S_k^{o}&=I_k^{o}E_k^{o},&
 R_k^{o}&=\frac{S_k^{o}}{B_{k-1}+\varepsilon_B}.
 \label{eq:pre}
\end{align}
SRP-o substitutes $R_k^o$ into~\eqref{eq:ramp} to obtain $p_k^o$. After making the request decision it applies~\eqref{eq:fs} and~\eqref{eq:us} and sets $B_k=\beta B_{k-1}+(1-\beta)S_k^o$. Each policy maintains its own baseline using the scores it has computed. The two baseline sequences can therefore differ even when the policies process identical increments.

Both policies are causal under the order of operations in Section~\ref{sec:feedback}, since neither uses an observation or a command beyond step $k$. The additional restriction in SRP-o concerns the normalization state, which must be fixed before the current increments become available. This distinction matters when evaluating how rapidly each policy responds to a large, isolated change.

\paragraph{Bounds induced by the update order.}
For nonnegative initial scales,~\eqref{eq:fs} implies $\sigma^f_{k,i}\ge (1-\beta)|\Delta f_{k,i}|$. The corresponding inequality for commands follows from~\eqref{eq:us}. Consequently, every normalized magnitude in SRP is bounded by $1/(1-\beta)=H_L$. Taking the root mean square preserves this bound, so $I_k,E_k\le H_L$ and $S_k\le H_L^2$. With $B_0\ge0$, the baseline update gives $B_k\ge(1-\beta)S_k$ and hence $R_k\le H_L$. For instance, at $L=1$ or $L=2$ the SRP ratio cannot exceed 2. With $\tau=1.5$, the discretionary request probability is therefore at most $2/3$. In SRP-o the denominator uses $B_{k-1}$, which can be arbitrarily small relative to the current score. The preceding bound on the ratio no longer follows, so the positive normalization constants and clipping in~\eqref{eq:ramp} are particularly relevant.

\subsection{Numerical comparison of SRP and SRP-o}\label{sec:worked}

Consider a step at which a discretionary request is permissible, with $L=20$, $\tau=1.5$ and $B_{k-1}=1.5$. Table~\ref{tab:worked} specifies common initial scales and increments for both policies. All denominators are positive and the additive normalization constants are assumed negligible relative to the scales and the baseline. Since~\eqref{eq:norm} squares the normalized increments, only their magnitudes are needed.

\begin{table}[htb]
\centering
\caption{Calculation of the normalized increments for a common initial state. The last two columns use the previous and updated scales, respectively. Distances are in meters, angles in radians and speed in meters per second.}
\label{tab:worked}
\small
\begin{tabular*}{.98\linewidth}{@{\extracolsep{\fill}}lrrrrr@{}}
\toprule
Component & Increment & Old scale & New scale & SRP-o ratio & SRP ratio\\
\midrule
Left distance & 0.060 & 0.020 & 0.0220 & 3 & 2.7273\\
Width         & 0.040 & 0.040 & 0.0400 & 1 & 1.0000\\
Heading error & 0.020 & 0.010 & 0.0105 & 2 & 1.9048\\
Steering      & 0.040 & 0.020 & 0.0210 & 2 & 1.9048\\
Speed         & 0.100 & 0.100 & 0.1000 & 1 & 1.0000\\
\bottomrule
\end{tabular*}
\end{table}

For the left-wall distance, SRP updates the scale to $0.95(0.020)+0.05(0.060)=0.022$\,m. The normalized magnitude is therefore $0.060/0.022\simeq2.7273$. Combining the five entries of the last column of Table~\ref{tab:worked} gives $I_k=\sqrt{(2.7273^2+1+1.9048^2)/3}\simeq2.006$ and $E_k=\sqrt{(1.9048^2+1)/2}\simeq1.521$. Using the unrounded values gives $S_k\simeq3.051$ and $B_k\simeq0.95(1.5)+0.05(3.051)\simeq1.578$. Equations~\eqref{eq:ratio} and~\eqref{eq:ramp} then yield $R_k\simeq1.934$ and $p_k\simeq0.623$.

For SRP-o the preceding scales give $I_k^o=\sqrt{14/3}$ and $E_k^o=\sqrt{5/2}$, with product $S_k^o=\sqrt{35/3}\simeq3.416$. Dividing by $B_{k-1}=1.5$ gives $R_k^o\simeq2.277$ and $p_k^o\simeq0.851$. For the same uniform draw of $0.70$, SRP-o issues a request and SRP does not. SRP-o then updates its baseline to approximately $1.596$. This example isolates the effect of the update order for one common initial state. The ordering of the two probabilities at this step does not determine the ordering of the request rates over a complete lap.

\subsection{Request admission and mandatory updates}

The two policies share three additional rules. First, the scheduler issues an initial request to obtain the first correction. Second, it suppresses further requests while a reply is pending. Third, once a reply has arrived, the scheduler requires a new request if the elapsed time $h_k$ since the last reception strictly exceeds $n_{\max}L$ and the request slot is free. The controller processes arrivals before testing admission, so a new request is permissible on the same step as a reception. The resulting binary decision is
\begin{equation}
 q_k=\begin{cases}
  0, & \text{a request is still pending},\\
  1, & \text{no reply has ever arrived and none is pending},\\
  1, & \text{the slot is free and }h_k>n_{\max}L,\\
  \mathbf 1\{V_k<p_k\}, & \text{otherwise},
 \end{cases}
 \label{eq:admission}
\end{equation}
where $V_k$ is an independent uniform draw on $[0,1)$. For SRP-o, $p_k^o$ replaces $p_k$ in the last case. The indicator equals one when its argument is true and zero otherwise. Equation~\eqref{eq:admission} explains why the mean of the probabilities in~\eqref{eq:ramp} can differ substantially from the measured CCR. The scheduler suppresses requests on occupied steps and mandates them at initialization and after a prolonged interval without a reply.

\begin{table}[htb]
\centering
\caption{Sequence of operations for one control update. Both policies use the same steps 1--3 and 7. The implementation updates the statistics on every sample after initialization, including steps with a pending request. Initial scales, normalization constants and the initial baseline are specified before execution.}
\label{tab:procedure}
\small
\renewcommand{\arraystretch}{1.12}
\begin{tabularx}{\linewidth}{@{}c@{\hspace{1.1em}}>{\raggedright\arraybackslash}X>{\raggedright\arraybackslash}X@{}}
\toprule
Step & SRP & SRP-o\\
\midrule
1 & \multicolumn{2}{p{.90\linewidth}@{}}{Process a due reply. Recover $f^E_s$ by scan index, set $c_s=f^C_s-f^E_s$, record the reception time and release the slot.}\\
2 & \multicolumn{2}{p{.90\linewidth}@{}}{Run the edge DNN. Use~\eqref{eq:blend} if a correction is available. Compute and issue $u_k$ using the reactive controller.}\\
3 & \multicolumn{2}{p{.90\linewidth}@{}}{At the first step, set $q_0=1$ and go to step 7. Otherwise compute both increments using~\eqref{eq:increments}.}\\
\midrule
4 & Update both scales. Compute $I_k$, $E_k$ and $S_k$ with the updated scales.
  & Use the stored scales to compute $I_k^o$, $E_k^o$ and $S_k^o$.\\
5 & Update $B_k$ and compute $R_k$.
  & Compute $R_k^o$ with $B_{k-1}$.\\
6 & Apply the ramp and~\eqref{eq:admission}.
  & Apply the ramp and~\eqref{eq:admission}. Then update both scales and the baseline.\\
\midrule
7 & \multicolumn{2}{p{.90\linewidth}@{}}{If sending, archive $(k,f^E_k)$, submit the current scan and mark the slot busy. Store $(f^E_k,u_k)$ for the next step.}\\
\bottomrule
\end{tabularx}
\end{table}

Table~\ref{tab:procedure} specifies the order of computation. One possible initialization uses typical nonzero increments from training laps for the component scales and the corresponding scores for $B_0$. With zero initial scales and very small normalization constants, even a moderate initial motion can produce a very large SRP-o ratio. Continuing to update the statistics on steps with a pending request ensures that the next decision reflects motion during the delay. Holding the statistics fixed throughout that interval would define a different policy.

With $d_f$ feature components and $d_u$ command components, the updates involve a constant number of operations per component, followed by scalar operations on the two scores. The arithmetic cost and storage for these statistics are both $O(d_f+d_u)$. This count excludes DNN inference, observation storage and communication buffers. Establishing a worst-case execution time additionally requires a model or measurements of the target processor.

\subsection{Bounds on request frequency and source age}\label{sec:cap}

Let $s_i$ denote the issue step of request $i$ and $g_i=s_{i+1}-s_i$ the gap between consecutive requests. Assume reliable delivery with a fixed positive integer delay $L$, an integer $n_{\max}\ge0$ and the order of operations in Table~\ref{tab:procedure}. The slot remains occupied until step $s_i+L$. At that step, $h_k$ resets to zero. If the scheduler issues no intervening request, the first step satisfying $h_k>n_{\max}L$ occurs $n_{\max}L+1$ steps later. The earliest eligible step and the latest mandatory step therefore give
\begin{equation}
     L\le g_i\le (n_{\max}+1)L+1 .
     \label{eq:gapbound}
\end{equation}
The mean of any collection of consecutive gaps lies between the same bounds. Since each gap accounts for one subsequent request, taking reciprocals yields a lower bound of $1/[(n_{\max}+1)L+1]$ and an upper bound of $1/L$ on any limiting call rate. For a finite episode one must also account for the initial request. With the first request at zero and a minimum separation of $L$ steps, at most $\lceil N/L\rceil$ requests can occur in $N$ steps, by the same counting argument as in~\eqref{eq:periodic}.

After the first reception, the source age in each cycle attains its maximum one step before the next reception. At this instant the most recently available observation still has index $s_i$, so its age is $(s_{i+1}+L-1)-s_i=g_i+L-1$. Substituting the upper bound from~\eqref{eq:gapbound} gives
\begin{equation}
          a_k\le(n_{\max}+2)L .
          \label{eq:agebound}
\end{equation}
For $L=20$ and $n_{\max}=5$, the maximum gap is 121 steps and the maximum source age is 140 steps. For $n_{\max}=3$ the corresponding bounds are 81 and 100 steps. The distinction between the refresh threshold and the source age accounts for both the age of the observation at its reception and the additional delay before the next forced request returns.

At $L=20$ the long-run CCR cannot exceed $5\%$ for any policy restricted to one outstanding request under these assumptions. The measured rate of approximately $4.4\%$ is close to this upper bound. The admission rule alone therefore accounts for a substantial part of the reduction in requests relative to an always-call service. Section~\ref{sec:extensions} develops a comparison under identical admission constraints to isolate the contribution of scan selection.

\section{Experimental Evaluation on F1TENTH}\label{sec:evaluation}

We evaluate the two proposed scheduling policies in closed-loop simulations on F1TENTH circuits~\cite{okelly2019f1tenth}. Our first objective is to determine how frequently SRP and SRP-o request cloud inference and how the resulting trajectories compare with those obtained under the reference policies of Section~\ref{sec:alternatives}. Our second objective is to determine how tracking performance changes as the delay increases. We also quantify how the restriction on outstanding requests constrains the rates achievable by SRP and SRP-o, using the bounds derived in Section~\ref{sec:cap}.

\subsection{Experimental design}

All policies use the same LiDAR-based edge and cloud DNNs, feature representation, fusion mechanism and reactive control law. We first fix the delay at $L=20$ simulation steps. We then evaluate the configurations selected for this delay at additional delays of 10, 40 and 80 steps. In each case the commands issued by the controller determine the subsequent position of the vehicle and hence the sequence of observations available to the scheduler.

We used ten circuits for training and parameter selection, namely Austin, Brands Hatch, Budapest, Catalunya, IMS, Melbourne, Oschersleben, Sakhir, Sepang and Zandvoort. We reserved seven additional circuits for evaluation, namely Mexico City, Monza, N\"urburgring, Shanghai, Silverstone, Sochi and Spa. Each episode consisted of an attempt to complete one lap, with repeated trials on each circuit. This separation tests the transfer of the selected configurations to different track geometries within the same simulator and control architecture.

Both SRP and SRP-o used $\tau=1.5$. The selected refresh multipliers were $n_{\max}=5$ for SRP and $n_{\max}=3$ for SRP-o. The low-rate configurations used fixed base weights for the individual features with age-dependent attenuation and an age-decay parameter $\lambda=4.0$. We selected these parameters on the training circuits and kept them fixed for evaluation. We followed the same selection procedure for the principal Monte Carlo dropout policy and also evaluated a second configuration with a request rate closer to those of SRP and SRP-o. Since the two proposed policies differ in both their normalization order and their selected refresh multiplier, their measured difference reflects both design choices.

\begin{table}[tb]
\centering
\caption{Closed-loop results on the seven held-out circuits at $L=20$. Each row gives one policy configuration. Max CTE is the mean of the per-episode maximum absolute deviations.}
\label{tab:results}
\small
\renewcommand{\arraystretch}{1.06}
\begin{tabular*}{.97\linewidth}{@{\extracolsep{\fill}}lrrr@{}}
\toprule
Policy & CCR (\%) & Mean Max CTE (cm) & RMSE (cm)\\
\midrule
Always call & 100.000 & 62.191 & 14.169\\
Deviation threshold & 71.937 & 61.360 & 13.893\\
Bernoulli with guard & 42.217 & 51.962 & 9.867\\
Independent Bernoulli & 40.260 & 52.753 & 9.921\\
Period 4 & 25.001 & 54.830 & 10.196\\
BNN (Monte Carlo dropout) & 15.857 & 49.921 & 13.660\\
Period 10 & 10.006 & 55.736 & 10.550\\
Period 15 & 6.670 & 55.824 & 10.359\\
\midrule
SRP & 4.367 & 53.067 & 10.447\\
SRP-o & 4.289 & 53.458 & 10.505\\
BNN (lower-rate setting) & 3.512 & 81.861 & 18.514\\
Never call & 0.000 & 56.843 & 12.950\\
\bottomrule
\end{tabular*}
\end{table}

\subsection{Communication cost and tracking performance}

\begin{figure}[htb]
\centering
\includegraphics[width=.82\linewidth]{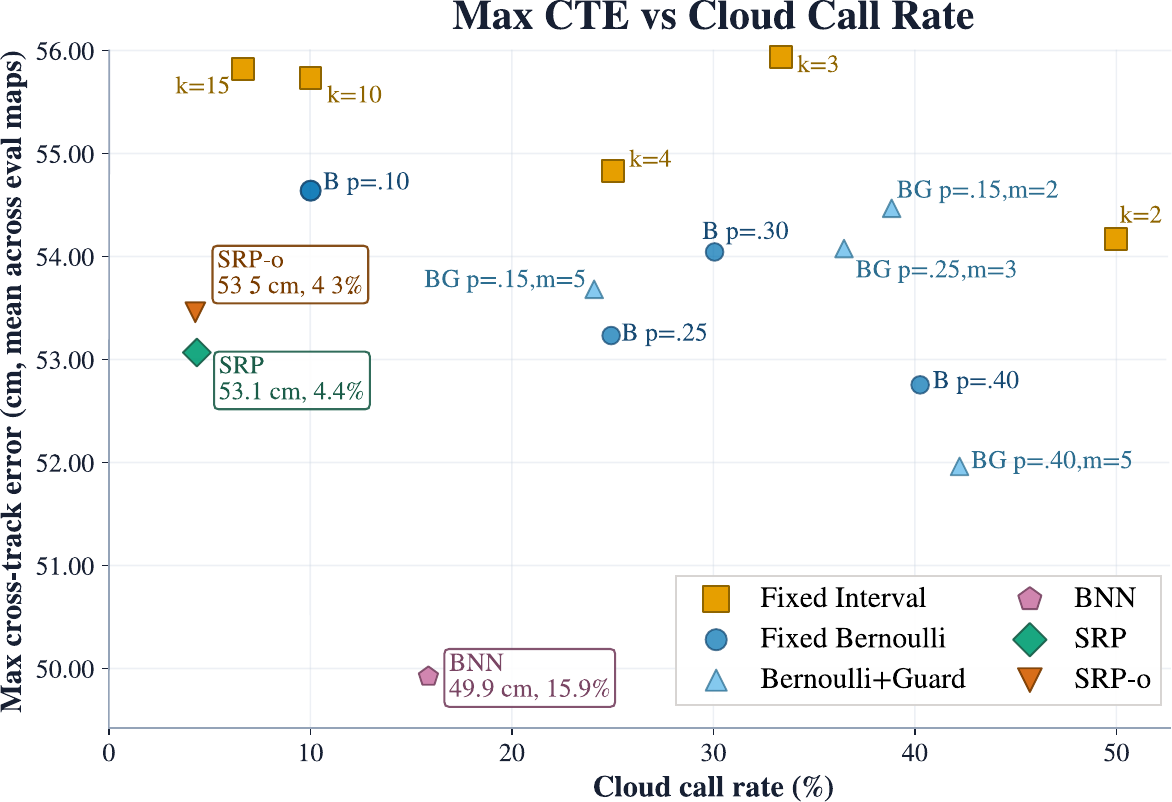}
\caption{Mean maximum cross-track error as a function of cloud-call rate at $L=20$. The plot uses $k$ for the request period $P$, B for independent Bernoulli requests and BG for Bernoulli requests with a guard. Table~\ref{tab:results} includes additional configurations outside the displayed range.}
\label{fig:tradeoff}
\end{figure}

Table~\ref{tab:results} presents the cloud-call rate (CCR), mean maximum cross-track error (Max CTE) and root mean square error (RMSE) for the seven evaluation circuits. Figure~\ref{fig:tradeoff} shows the dependence of the mean maximum deviation on the request rate for selected configurations. We first assess the effect of adding the cloud estimator to a local controller, then compare policies according to the frequency of inference and the tracking criterion.

\paragraph{Local inference and unconditional cloud inference.}
With local inference alone, the mean Max CTE is 56.843\,cm and the RMSE is 12.950\,cm. Introducing SRP reduces these quantities by 3.776 and 2.503\,cm, respectively. Requesting cloud inference at every step increases both errors relative to local inference alone. Equation~\eqref{eq:benefit} identifies a mechanism by which an accurate estimate of a past observation can increase the current error. Determining its contribution to this particular result would require the paired local and cloud errors for individual scans.

\paragraph{Comparison with periodic requests.}
The lowest-rate periodic policy evaluated issues one request every 15 steps. Relative to this policy, SRP reduces the CCR by $6.670-4.367=2.303$ percentage points, or $2.303/6.670\simeq34.5\%$ of requests per step. The mean maximum deviation decreases by $55.824-53.067=2.757$\,cm. The RMSE increases by $10.447-10.359=0.088$\,cm. For SRP-o the corresponding differences are $35.7\%$ fewer requests per step, a 2.366\,cm reduction in mean Max CTE and a 0.146\,cm increase in RMSE. Hence the ranking depends on whether the objective emphasizes the peak deviation during each lap or the errors accumulated over all samples.

The periodic policies with periods 4 and 10 also yield larger mean peaks at higher request rates than either proposed policy. Period 4 achieves a lower RMSE than both. None of the evaluated periodic policies has exactly the same CCR as SRP or SRP-o. A period of 23 steps would give an asymptotic CCR of $100/23\simeq4.348\%$, close to the observed SRP rate. Establishing its tracking performance requires a separate closed-loop experiment because the error need not vary monotonically with the period.

\paragraph{Comparison with predictive uncertainty and randomized scheduling.}
The principal Bayesian neural network (BNN) configuration achieves the lowest mean Max CTE in Table~\ref{tab:results}, 49.921\,cm. This represents a reduction of 3.146\,cm relative to SRP, with $15.857/4.367\simeq3.63$ times as many requests per step and an increase of 3.213\,cm in RMSE. We observed no collisions or step-cap failures for this configuration. At a CCR of $3.512\%$, the second BNN configuration yields a mean peak of 81.861\,cm and an RMSE of 18.514\,cm, with frequent collisions. Its CCR is 0.855 percentage points below that of SRP. The result characterizes this calibration of the uncertainty criterion. Other calibrations at comparable rates require independent evaluation.

The guarded Bernoulli policy attains the lowest RMSE in Table~\ref{tab:results}. Both Bernoulli policies in the table yield slightly smaller mean peaks than SRP and issue more than nine times as many requests per step. The additional settings in Fig.~\ref{fig:tradeoff} show that increasing the nominal request probability need not reduce the measured peak. Comparing the lowest error attained by each policy therefore requires specifying the communication rate at which it was attained.

\subsection{Effect of the admission constraint}

For a fixed delay $L$, every request remains outstanding for $L$ steps. Over $N$ control steps, the $Q_N$ requests contribute $LQ_N$ occupied request intervals of one step each, apart from the intervals extending beyond the observation horizon. Dividing by $N$ and taking the long-run limit yields $L\rho$ as the mean number of outstanding requests for a limiting request fraction $\rho$. With a single slot, this number also equals the fraction of time for which the slot is occupied. Using the aggregate CCRs as estimates of long-run fractions gives $20(0.04367)=0.8734$ for SRP and $20(0.04289)=0.8578$ for SRP-o.

At these rates, the effective mean intervals between requests are $1/0.04367\simeq22.90$ and $1/0.04289\simeq23.32$ steps, respectively. Subtracting the 20 steps required for delivery leaves approximately 2.90 steps for SRP and 3.32 steps for SRP-o between reception and the next request. By comparison, period 15 requires $20/15\simeq1.33$ outstanding requests on average, and requesting at every step requires 20 after startup. Thus the higher-rate reference policies necessarily allow overlapping requests. The measured reduction in traffic reflects both the restriction on outstanding requests and the decisions made when the slot is available. Section~\ref{sec:extensions} develops a comparison that controls for this distinction.

\subsection{Spatial distribution of requests}

\begin{figure}[htb]
\centering
\includegraphics[width=\linewidth]{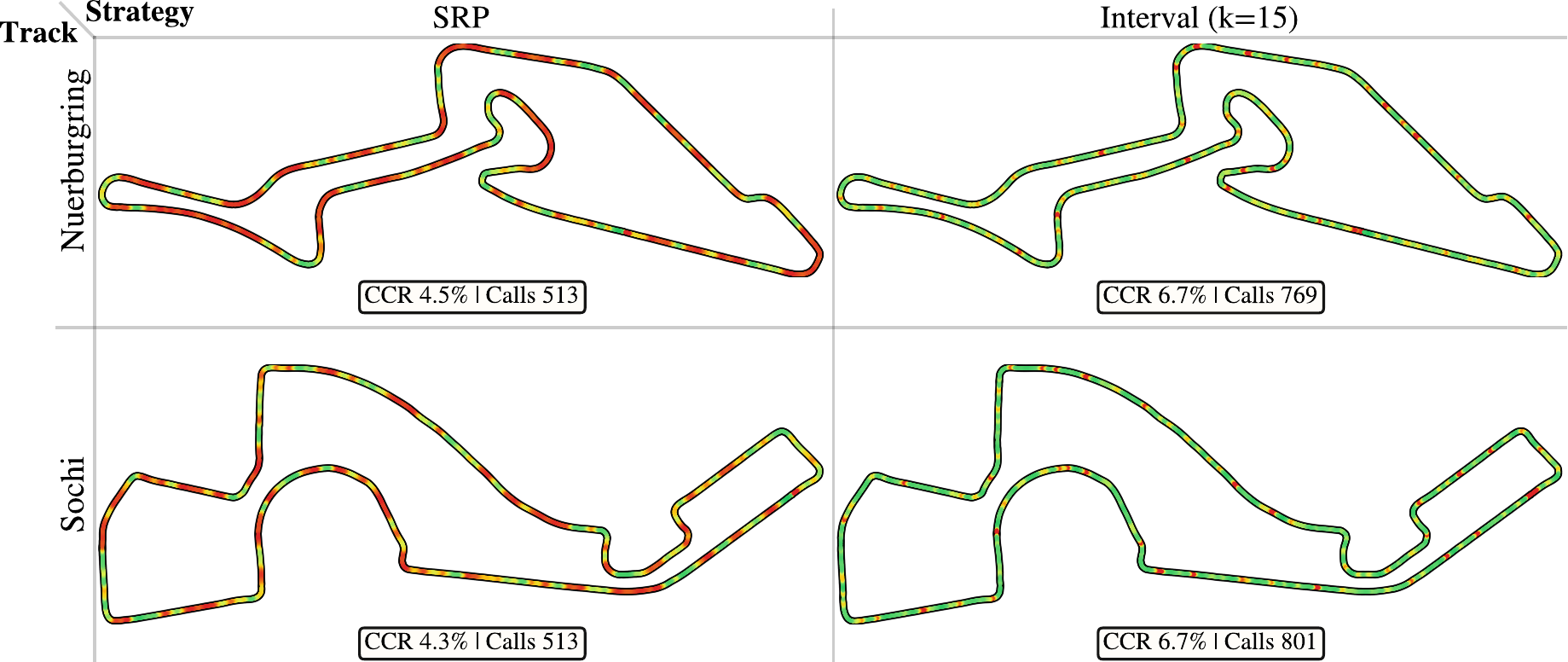}
\caption{Spatial distribution of requests on representative laps at the N\"urburgring (upper row) and Sochi (lower row). The left column corresponds to SRP and the right column to a fixed period of 15 steps. Counts and rates refer to the individual laps shown.}
\label{fig:maps}
\end{figure}

In Fig.~\ref{fig:maps}, SRP issues 513 requests on the N\"urburgring lap, compared with 769 for period 15. On the Sochi lap the corresponding counts are 513 and 801. The two SRP rates differ, $4.5\%$ and $4.3\%$, because the laps require different numbers of control steps. A fixed period in time can itself lead to nonuniform spacing in distance. For example, halving the speed halves the distance traveled between periodic requests.

To distinguish increased demand for cloud estimates in bends from increased time spent in those bends, one can divide the track into spatial bins. Let $n_j$ be the number of sampled steps in bin $j$, $e_j$ the number of steps at which a request is admissible and $c_j$ the number of requests issued. For positive denominators, $c_j/n_j$ measures requests per step in the bin, whereas $c_j/e_j$ measures the fraction of available opportunities used. Separating mandatory and discretionary requests and comparing bins at similar speeds would further isolate the effect of the score. Recording each proposed request, including those suppressed by the admission rule, would make this comparison possible. It is also necessary to distinguish where a scan was sent from where the controller first used the reply. A request issued during a turn may influence steering only on the subsequent straight. The two example laps illustrate the spatial variation but do not supply the denominators needed for this analysis.

\subsection{Sensitivity to cloud delay}

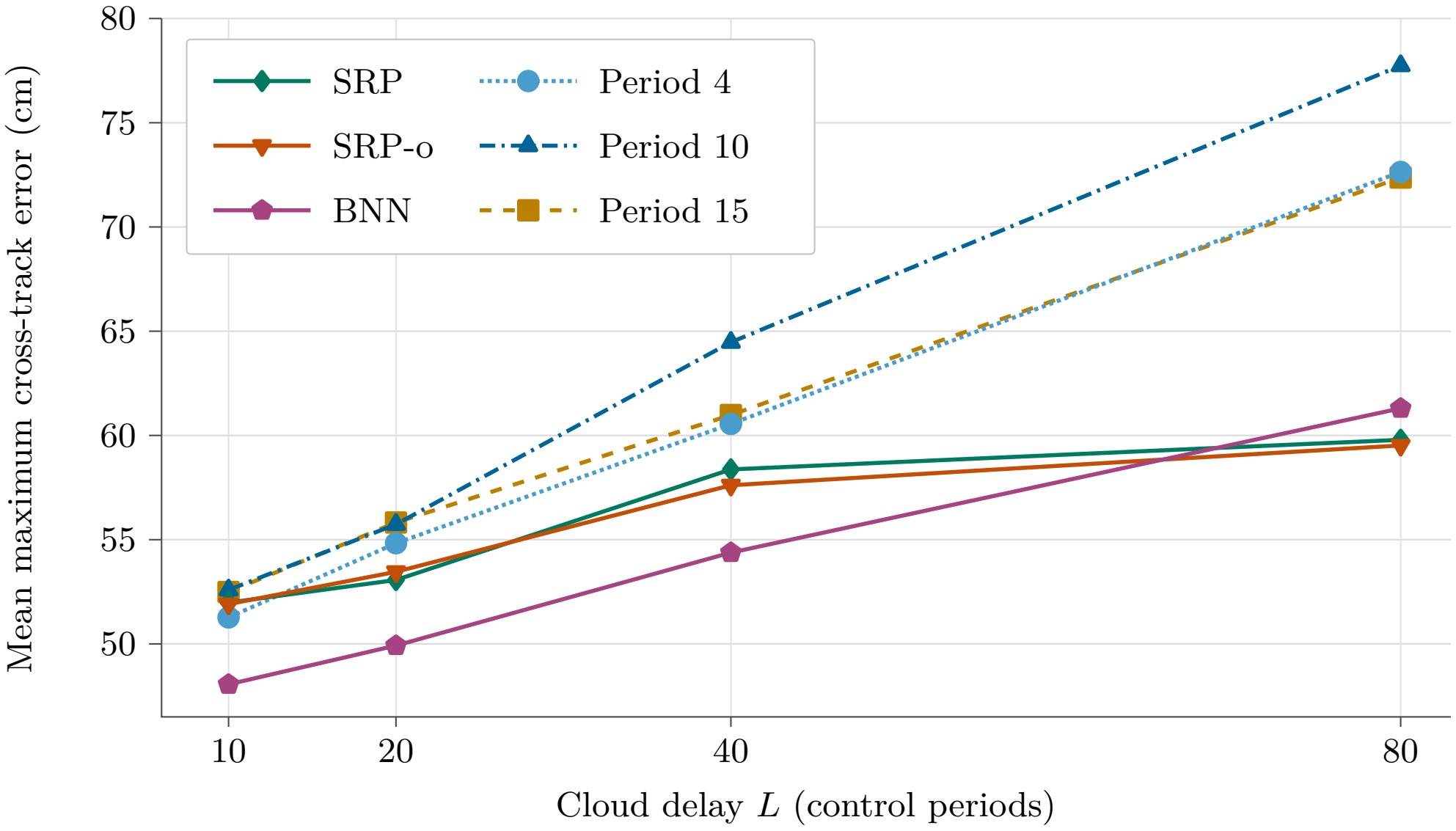
\begin{figure}[htb]
\centering
\begin{tikzpicture}[x=.151cm,y=.188cm,font=\small]
\definecolor{colorSRP}{HTML}{007B60}
\definecolor{colorOnline}{HTML}{C44E05}
\definecolor{colorFifteen}{HTML}{BB8000}
\definecolor{colorTen}{HTML}{006496}
\definecolor{colorFour}{HTML}{489DCC}
\definecolor{colorBNN}{HTML}{A64482}
\tikzset{
  curve/.style={line width=1.05pt,mark size=2.35pt,line join=round},
  srp/.style={curve,colorSRP,mark=diamond*,mark options={solid}},
  online/.style={curve,colorOnline,mark=triangle*,mark options={solid,rotate=180}},
  fifteen/.style={curve,colorFifteen,dashed,mark=square*,mark options={solid}},
  ten/.style={curve,colorTen,dash pattern=on 4pt off 1.6pt on .8pt off 1.6pt,
    mark=triangle*,mark options={solid}},
  four/.style={curve,colorFour,densely dotted,mark=*,mark options={solid}},
  bnn/.style={curve,colorBNN,mark=pentagon*,mark options={solid}}}
\foreach \y in {50,55,...,80}{
  \draw[black!14] (6,\y)--(83,\y);
  \draw[black!70] (6,\y)--++(-.75,0) node[left,font=\footnotesize,text=black] {\y};
}
\foreach \x in {10,20,40,80}{
  \draw[black!11] (\x,46.5)--(\x,80);
  \draw[black!70] (\x,46.5)--++(0,-.48) node[below,font=\footnotesize,text=black] {\x};
}
\draw[black!70] (6,80)--(6,46.5)--(83,46.5);
\node at (44.5,42.15) {Cloud delay $L$ (control periods)};
\node[rotate=90] at (-2.3,63.25) {Mean maximum cross-track error (cm)};
\draw[fifteen] plot coordinates {(10,52.49) (20,55.824) (40,60.98) (80,72.37)};
\draw[ten]     plot coordinates {(10,52.59) (20,55.736) (40,64.47) (80,77.74)};
\draw[four]    plot coordinates {(10,51.27) (20,54.830) (40,60.55) (80,72.64)};
\draw[srp]     plot coordinates {(10,51.98) (20,53.067) (40,58.37) (80,59.79)};
\draw[online]  plot coordinates {(10,51.91) (20,53.458) (40,57.61) (80,59.52)};
\draw[bnn]     plot coordinates {(10,48.06) (20,49.921) (40,54.38) (80,61.30)};
\filldraw[draw=black!23,fill=white,rounded corners=1pt] (7.5,68.7) rectangle (45,79);
\foreach \kind/\desc/\x/\y in {srp/SRP/9.1/77,online/SRP-o/9.1/73.9,bnn/BNN/9.1/70.8,
  four/Period 4/25/77,ten/Period 10/25/73.9,fifteen/Period 15/25/70.8}{
  \draw[\kind,mark indices={2}] plot coordinates {(\x,\y) ({\x+2.9},\y) ({\x+5.8},\y)};
  \node[anchor=west,font=\footnotesize] at ({\x+6.35},\y) {\desc};
}
\end{tikzpicture}
\caption{Mean maximum cross-track error for four cloud delays. The points at $L=20$ are the nominal results in Table~\ref{tab:results}. The other points correspond to the same configurations evaluated at delays of 10, 40 and 80 steps. Lines connect the measured operating points.}
\label{fig:delay}
\end{figure}

At a delay of 10 steps, the mean maximum deviations in Fig.~\ref{fig:delay} range from approximately 48 to 53\,cm. At the nominal delay of 20 steps, SRP and SRP-o yield 53.067 and 53.458\,cm, respectively. At 40 steps, SRP-o yields 57.61\,cm, compared with 60.55\,cm for period 4, 64.47\,cm for period 10 and 60.98\,cm for period 15. At 80 steps the two proposed policies yield approximately 59--60\,cm, while the three periodic configurations yield approximately 72--78\,cm. The mean maximum deviation of the principal BNN configuration increases from approximately 48.1 to 49.9, 54.4 and 61.3\,cm over the four delays. Its CCR remains in the range of approximately $15.8$--$16.5\%$, with no observed collisions or step-cap failures.

\paragraph{Dependence of the scheduling rule on delay.}
Although $\tau$ and $n_{\max}$ remain fixed, the normalization factor $\beta=1-1/\max(2,L)$ and the refresh threshold $n_{\max}L$ vary with the delay. In addition, the maximum long-run CCR under~\eqref{eq:gapbound} falls from $10\%$ at a delay of 10 steps to $5\%$, $2.5\%$ and $1.25\%$ at the other delays. The request intervals of the periodic policies remain unchanged. Consequently, the experiment characterizes each complete policy as the delay changes. Isolating the effects of delay compensation, the admission constraint and scan selection requires varying these factors independently.

\paragraph{Scope of the experimental evidence.}
The aggregate results quantify request rates and tracking performance. The collision, minimum-clearance and step-cap measurements are incomplete across configurations. The means alone do not provide the individual lap measurements and trial counts required to estimate statistical uncertainty. In particular, the 0.391\,cm difference between the nominal mean peaks of SRP and SRP-o does not establish a statistically significant advantage for either policy. Measurements of network variability, physical sensor errors and onboard execution times, including the cost of repeated dropout evaluations, are required to assess transfer to a physical vehicle.

\section{Extensions of the Proposed Scheduling Policies}\label{sec:extensions}

The evaluation in Section~\ref{sec:evaluation} compares the tracking performance and request rates of complete policies. Isolating the contribution of adaptive scan selection requires controlling for the restriction on outstanding requests. Establishing conditions under which a request may safely be deferred requires a further analysis of the intervening motion. We develop experimental designs and analytical criteria for these two extensions, then consider systems with several vehicles, alternative inference services and different pairs of local and remote networks. The numerical examples in this section illustrate the proposed analyses independently of the F1TENTH measurements.

\subsection{Controlling for request frequency and admission constraints}

A direct comparison would restrict every policy to one outstanding request. A scheduler that issues a new request at each reception has period $L$ under a fixed delay. At $L=20$, this scheduler attains the maximum long-run CCR of $5\%$ derived in Section~\ref{sec:cap}. A second periodic scheduler with period 23 would operate at approximately the observed SRP rate. Comparing these two periodic policies would quantify the effect of regularly deferring a request. Comparing the second policy with SRP and SRP-o would then indicate whether selecting the time of deferral in response to the vehicle's motion yields a further improvement.

\paragraph{A randomized reference policy with a prescribed rate.}
A third reference policy can attain any feasible long-run rate $0<\rho_\star\le 1/L$ in the absence of a mandatory refresh rule. The scheduler conducts independent Bernoulli trials with success probability $p$ only on steps when the slot is free, beginning on the reception step. Let $W$ count the failures preceding the first success. The inter-request gap is $L+W$ because $W=0$ corresponds to a new request at reception. Under~\eqref{eq:geometric}, $W$ has the distribution of $G-1$, so $\mathbb E[W]=(1-p)/p$. Taking the reciprocal of the mean gap and then solving for the probability that achieves $\rho_{\rm slot}=\rho_\star$ gives
\begin{equation}
  \rho_{\rm slot}=\frac{1}{L+(1-p)/p},\qquad
  p=\frac{1}{1/\rho_\star-L+1}.
  \label{eq:slot}
\end{equation}
For $L=20$ and $\rho_\star=0.04367$, the probability of issuing a request conditional on a free slot must be approximately $0.2565$. Setting $p=0.04367$ on the eligible steps would yield a CCR of only $2.39\%$, because the steps on which a request is pending also count in the denominator of~\eqref{eq:ccr}. Matching the conditional probabilities of policies with different admission rules can therefore produce considerably different request rates.

To include the same refresh guard as SRP, define $M=n_{\max}L+1$. The guard replaces $W$ by $\min(W,M)$, whose expectation is $\sum_{j=1}^{M}(1-p)^j$ by the summation argument in Section~\ref{sec:alternatives}. This sum decreases continuously and strictly from $M$ to zero as $p$ increases from zero to one. Accordingly, the reciprocal of the mean gap increases continuously from $1/(L+M)$ to $1/L$. Bisection on $[0,1]$ yields a value of $p$ for each target in this interval. Target rates should be fixed on the development circuits before evaluation on held-out circuits.

\paragraph{Experimental design and statistical analysis.}
A controlled comparison would fix the admission rule, fusion weights, age decay, refresh guard, initial conditions and computational budget. The request criteria would include feature shift alone, command change alone, their product, predictive dispersion estimated by dropout and the randomized reference policy. To distinguish the effect of update order from that of the guard, the first comparison would hold $n_{\max}$ fixed across the two update orders. A second comparison would vary the guard while holding the order fixed. At each delay $L$, evaluating both $\beta(L)$ and a constant $\beta$ while varying the fusion decay independently would separate the effects of normalization and attenuation. The evaluation should include the actual rates on held-out circuits as well as the rates targeted during calibration.

Pairing runs by circuit, initial pose and realization of the external disturbances would control for variation in those factors. Each policy must generate its own closed-loop trajectory, since different requests may alter subsequent observations. The measurements would include paired differences in peak error and RMSE, failure fractions and completion times. To quantify between-circuit variation, one could resample circuits and then resample paired trials within the selected circuits, retaining the two observations of each pair together. Given the seven held-out circuits, individual circuit results would complement the resulting uncertainty intervals. Treating adjacent scans within a lap as independent trials would substantially overstate the effective sample size.

\subsection{Estimating the expected control benefit of a request}

A large shift-response score indicates simultaneous changes in estimated features and issued commands, even on a maneuver for which the local network is sufficiently accurate. An alternative criterion would estimate the reduction in future control loss attributable to a request. Let $\mathcal I_k$ denote the information available at decision time, including recent features and commands, the last correction, its age and any outstanding work. At a step at which both decisions are admissible, consider two simulated continuations of length $H_p$ with a common initial state. The continuations differ in the initial request decision and use the same policy thereafter. Define
\begin{equation}
  J_b(\mathcal I_k)=
   \mathbb E\!\left[
       \sum_{j=k}^{k+H_p-1}\bigl(\ell(x_j,u_j)+\mu q_j\bigr)
       +\ell_f(x_{k+H_p})
       \,\middle|\,\mathcal I_k,\ \text{choose }q_k=b
   \right],\quad b\in\{0,1\}.
 \label{eq:voi}
\end{equation}
The stage cost $\ell$ penalizes undesirable motion, $\ell_f$ is the terminal cost and $\mu$ expresses the cost of one request in the same units. The condition $\text{choose }q_k=b$ specifies that the initial decision is set by the experiment. A comparison based solely on naturally occurring requests and skips would confound the effect of requesting with the difficulty of the scene that elicited the decision. The net benefit of issuing a request is $J_0-J_1$. A positive difference favors the request. Both continuations enforce the admission rule, so the difference includes the effect of forgoing a potentially more informative scan while the current request remains outstanding.

Under~\eqref{eq:plant}, a reply received at step $k+L$ can first alter the command $u_{k+L}$ and hence the state $x_{k+L+1}$. For a cost that evaluates position and request charges, a horizon ending at $x_{k+L}$ would include the request charge before any possible improvement in position. A horizon suitable for a delay of ten steps may thus be inadequate for a delay of eighty steps. An experiment could train a compact predictor of $J_0-J_1$ using paired simulator continuations and compare its decisions with SRP, SRP-o and the reference policies at a common request rate. The computation of the predicted benefit would have to meet the local decision deadline.

In~\eqref{eq:voi}, several moderate tracking errors can contribute more to the sum than a single large deviation. To incorporate a peak objective, one can augment the state with the running maximum $P_{j+1}=\max\{P_j,|y_{j+1}|\}$, initializing $P_k$ with the peak observed through the current step. Including $P_{k+H_p}$ in $\ell_f$ then assigns a cost directly to the largest excursion.

\subsection{Sufficient conditions for safe operation before reception}

The shift-response score provides a criterion for scheduling additional information. A safety condition must also account for the motion that occurs before this information can affect the vehicle. For a scalar component of lateral deviation, consider a local model with bounded feature error and disturbance,
\begin{equation}
        z_{j+1}=a z_j+b e_j+w_j,\qquad
        |e_j|\le \bar e_j,\quad |w_j|\le \bar w .
        \label{eq:toyplant}
\end{equation}
where $z_j$ denotes the deviation, $e_j$ a feature error and $w_j$ a disturbance that includes bounded model mismatch. The bound in~\eqref{eq:envelope} supplies a possible choice of $\bar e_j$ if its assumptions hold in the operating region. Given an initial bound $|z_k|\le r_0$, we obtain the following sequence of upper bounds by the triangle inequality.
\begin{equation}
 r_{i+1}=|a|r_i+|b|\bar e_{k+i}+\bar w,\qquad |z_{k+i}|\le r_i .
 \label{eq:tube}
\end{equation}
For the induction step, assume $|z_{k+i}|\le r_i$. Taking absolute values in~\eqref{eq:toyplant} gives $|z_{k+i+1}|\le |a||z_{k+i}|+|b||e_{k+i}|+|w_{k+i}|$. Applying the three bounds yields the expression for $r_{i+1}$ in~\eqref{eq:tube} and completes the induction from $r_0$. For constant $d=|b|\bar e+\bar w$, repeated substitution gives
\[
 r_i=|a|^i r_0+d\sum_{t=0}^{i-1}|a|^t
 =\begin{cases}
  |a|^i r_0+d(1-|a|^i)/(1-|a|), & |a|\ne1,\\
  r_0+i d, & |a|=1 .
 \end{cases}
\]
Each disturbance contribution is multiplied by $|a|$ once per intervening step. The resulting sum is geometric when $|a|\ne1$ and contains $i$ unit terms when $|a|=1$. For a prescribed admissible deviation $r_{\rm lim}$, a sufficient condition is $r_i\le r_{\rm lim}$ at every step through the first possible intervention. A terminal bound alone may overlook an intermediate excursion when the uncertainty varies with time.

\paragraph{Effect of deferring a request by one step.}
Let $|a|=0.9$, $r_0=0.100$\,m, $d=0.030$\,m and $r_{\rm lim}=0.175$\,m. The first five bounds are $0.120$, $0.138$, $0.1542$, $0.16878$ and $0.181902$\,m. With $L=4$, the first four bounds certify the constraint through state $k+4$ if a request is issued at $k$. Deferring the request until $k+1$ postpones reception until $k+5$. The fifth bound exceeds $r_{\rm lim}$, so the sufficient condition no longer certifies the additional step. The actual trajectory may still remain within the admissible region.

Issuing the request at $k$ also requires an analysis of the continuation after reception. Suppose a successful update reduces the bound on the additive term to $0.010$\,m for the following step. The radius at $k+5$ is then bounded by $0.9(0.16878)+0.010=0.161902$\,m. Extending the guarantee indefinitely would require bounds for subsequent steps that account for deterioration as the correction ages, or a local controller capable of maintaining an invariant set. The assumed improvement after reception would need independent justification. If the reply can be lost, the controller must also have a safe local action available before the bound expires in that case.

\paragraph{Extension to the vehicle state.}
For the vehicle, a set-based analysis could propagate positions, headings and speeds under feedback~\cite{althoff2021set,girard2005reachability}. An augmented state would include the stored correction, the source index of any pending request and the timing variables that determine which actions are admissible. A verified policy would require a safe continuation for each permitted delivery time and every admissible estimation error. A decision to skip a request would require a corresponding continuation after the skip. If continued operation at the current speed cannot be certified, a local speed reduction, a backup controller or another verified maneuver may be necessary~\cite{ames2019control,narasimhan2024safe}. Certifying continuous clearance additionally requires the vehicle footprint and the swept region between samples. The scalar example establishes the form of the check under stated assumptions. Applying it to the racing vehicle would require validation of the model and its constants.

\subsection{Variable delays and coordination of multiple vehicles}

If the delay of a new request is unknown when the scheduler evaluates a scan, the policy must choose its normalization interval using information available at that time. One option is to set $H_L$ from a running estimate of earlier delays and define the refresh threshold separately as an integer $H_{\rm ref}$ in control steps. Suppose each request returns successfully within $L_{\max}$ steps and the scheduler admits only one outstanding request. The latest available observation is then at most $L_{\max}$ steps old on reception. The refresh rule guarantees that a new request is issued at most $H_{\rm ref}+1$ steps later, and its reply arrives within a further $L_{\max}$ steps. Immediately before this next reception the source age is therefore at most $2L_{\max}+H_{\rm ref}$. With $L_{\max}=L$ and $H_{\rm ref}=n_{\max}L$, this recovers~\eqref{eq:agebound}. A loss or an unbounded service delay invalidates the delivery assumption. A timeout can release the slot for another request, but guaranteeing a finite source age also requires a bound on the time until successful reception.

\paragraph{Selection among local and remote services.}

A system with a local network, a nearby server and a remote data center would introduce a destination choice at each eligible step. Each destination $i$ could be characterized by a distribution of the delay $L_i$ until first use, an error model conditioned on the scan, a payload size and a price. With one request slot, the scheduler would either defer the request or commit the slot to a particular destination. With multiple slots, an accurate estimate of an older observation may arrive after a faster estimate of a more recent one. One could compare a policy that discards out-of-order results with one that reassesses their incremental value given the correction already in use.

\paragraph{Shared inference capacity.}
For a fleet of $F$ vehicles, let $f_i$ be the sampling frequency of vehicle $i$, $\rho_i$ the fraction of its steps that result in a request arriving at the shared server, and $S_i$ the service time in seconds of such a request. Under reliable delivery, $\rho_i$ coincides with the actual call fraction. The mean arrival rate from that vehicle is $f_i\rho_i$ requests per second. Multiplying by the mean service time and summing over vehicles gives the offered load for a single server with unit service capacity,
\begin{equation}
        \mathcal U=\sum_{i=1}^F f_i\rho_i\,\mathbb E[S_i].
        \label{eq:load}
\end{equation}
The expectation is over requests arriving from vehicle $i$. A sustained load above one requires reduced admission, dropped requests or an increasing backlog. Even when $\mathcal U<1$, a particular reply may miss its deadline, as the two-robot example in Section~\ref{sec:robotics} demonstrates. A fleet experiment could compare equal service shares with priorities assigned according to each vehicle's remaining certified waiting time. Per-vehicle statistics on deadline misses and clearance would indicate whether an improvement in the fleet average coincides with poorer performance for individual vehicles.

\paragraph{Joint selection of perception models and scheduling policy.}
The temporal structure of the estimation error can affect the choice of local and remote networks. A local model with slightly larger instantaneous errors but a more persistent bias may admit a more effective correction, as~\eqref{eq:quadratic} suggests. A more accurate cloud model may lose its advantage through additional computation and queueing. Candidate pairs could first be assessed using the age-dependent moments in~\eqref{eq:quadratic} and then evaluated in closed loop at several link rates. A hardware experiment should record the times of scan capture, local inference, the request decision, transmission, queue entry and exit, remote inference completion, reception, first use and actuation. With the scheduling rule held fixed, these measurements would help distinguish changes in tracking induced by model accuracy from those induced by timing.

\section{Related Work}\label{sec:related}

Several design decisions determine how often a robot uses cloud inference, how much data it transmits and how its motion is affected by the replies. For instance, improving the local estimator may reduce the need for remote corrections. Compressing an observation can reduce the amount of data transmitted per request even if the request times remain unchanged. Limiting admission at the server can reduce the number of completed inferences while increasing the age of the estimates available for control. These mechanisms have different implications for tracking performance.

Section~\ref{sec:robotics} examined how the physical task determines the useful lifetime of a remote result. Here we relate the scheduling policies in this paper to the design of the complete feedback loop. We first consider how the controller and the perception networks determine the value of a correction. We then examine how computation and communication determine when a correction can affect a command. Finally, we distinguish the selection of observations for cloud inference from the choice of a transmitted representation and the allocation of resources at the server.

\subsection{Closed-loop evaluation of perception and scheduling}

The value of a second estimate depends on the trajectory that results from using it. Consider two runs with identical initial conditions, sensor noise and disturbances. At step $k$ the vehicle transmits a scan in one run and omits the request in the other. If the request has no effect on local timing and the same information determines all intervening commands, the trajectories coincide until the reply becomes available. If the correction then changes the steering command, subsequent scans may differ. Replaying a recorded lap can establish which requests a policy would issue on that sequence of observations. Evaluating the resulting trajectory requires closing the feedback loop. This dependence of the observation distribution on the policy is also central to sequential imitation learning~\cite{ross2011reduction}.

The camera viewpoint and the quantity to be estimated jointly determine the sensing problem. Detecting obstacles near a vehicle door using an omnidirectional camera, for instance, requires different geometric information from localizing a vehicle in an aerial image~\cite{scharfenberger2012robust,kruber2020vehicle}. With a vehicle-mounted sensor, a control action can change the viewpoint from which the next observation is acquired. Closed-loop perception explicitly accounts for this dependence~\cite{samal2021closedloop}. This dependence has implications for the independent updating of software components in software-defined vehicles~\cite{bordoloi2023autonomy-driven}. A steering software update can change both the input distribution of the perception network and the frequency of requests, even if the scheduler remains unchanged.

Cross-layer certification and quantitative safety-driven co-synthesis relate physical requirements to permissible implementation choices~\cite{chakraborty2019cross-layer,hobbs2024quantitative}. Work on CPSs with imperfect components considers how system requirements can still be met when individual components provide limited accuracy or timing guarantees~\cite{chakraborty2025designing,xu2026building}. For the present problem, a request can be deferred safely if local control can maintain the required clearance until a subsequent correction becomes effective and a safe continuation is available thereafter. Joint design of perception and computing architectures can enlarge this interval by improving the local estimate or shortening the response time~\cite{chakraborty2026perception}. SRP and SRP-o estimate when another observation merits remote processing. Certifying that an interval of deferral is admissible requires an additional analysis of the type developed in Section~\ref{sec:extensions}.

\paragraph{Sensitivity to errors in individual features.}
Neural architecture sizing allocates processing capacity among estimators~\cite{xu2024poster}. Joint graphics processing unit (GPU) partitioning and network sizing have been studied by relating per-component estimation uncertainty to the set of trajectories of a linear feedback system~\cite{xu2024gpu}. The F1TENTH platform supports closed-loop evaluation of perception and control algorithms~\cite{okelly2019f1tenth}. In LiDAR-based control on this platform, perturbations of the largest singular value of a local linearization have been used to prioritize the quantities to be estimated. The resulting network allocations were evaluated by measuring deviations from trajectories obtained with ideal perception~\cite{zhu2025safety-driven}. This metric isolates the contribution of perception error. The cross-track error in~\eqref{eq:tracking} also includes the excursion of the ideal trajectory relative to the centerline. For example, an initially displaced vehicle can follow its ideal recovery trajectory exactly and still exhibit a large maximum cross-track error.

The distinction between sensitivity and temporal variation is relevant to the choice of a request signal. For a real matrix $A$ with a simple positive singular value $\sigma$ and corresponding unit left and right singular vectors $u$ and $v$, the directional derivative of $\sigma(A+tP)$ at $t=0$ is $u^\top P v$~\cite{soderstrom1999perturbation}. This expression quantifies the local effect of a specified perturbation $P$ on the singular value. The increments in~\eqref{eq:increments} measure the changes in the estimated features and commands actually observed over a sampling period. A constant heading bias contributes zero to the heading increment after the initial transient, even when steering is highly sensitive to heading. Conversely, the heading can vary rapidly in a bend where both networks are accurate. The benefit of a delayed correction also depends on the persistence of the local error, as quantified in~\eqref{eq:quadratic}.

\paragraph{Allocation of local computation.}
Controller-aware pruning uses the effect on physical behavior to determine the extent to which a perception network can be reduced~\cite{chen2026pruning}. Trajectory-driven neural architecture search (NAS) evaluates candidates in closed loop~\cite{cortright2026nas}. Spectral perturbation NAS uses sensitivity to distribute a parameter budget among estimators before exploring their layer configurations~\cite{zhu2027spnas}. These methods and the policies in this paper address complementary design decisions. Reducing the size of the local model may increase the rate at which remote inference is requested. To quantify this effect, each local model could first be evaluated with cloud access disabled and then with the same request policy enabled. A second comparison, with the policy tuned separately for each model under a common communication budget, would measure the achievable tracking performance at that budget.

\subsection{Design and evaluation of the local and remote networks}

Two estimators with the same mean squared error can induce different request sequences. For example, consider a constant scalar prediction error $b$ and an error that alternates between $b$ and $-b$ on successive scans. Both have root mean square error $|b|$. The constant error contributes zero to each feature increment, whereas the alternating error contributes a term of magnitude $2|b|$. The running scales eventually adapt to a persistent oscillation. Its effect on the request rate also depends on the command response, the onset of the oscillation and the availability of the request slot. This example motivates the evaluation of architecture and training choices with the scheduler active.

\paragraph{Joint estimation of multiple features.}
Under squared loss, the optimal unrestricted predictor of a feature given a scan is its conditional mean~\cite{goodfellow2016deep}. Finite training data and a restricted network architecture limit the accuracy with which this function can be approximated using a stochastic optimizer such as Adam~\cite{kingma2015adam}. A small average loss can coexist with large errors on the subset of scans that induce requests. Multitask learning allows the predictors of wall distance, track width and heading to share intermediate representations~\cite{caruana1997multitask}. Sharing reduces redundant computation, but an error in the common representation can alter several outputs at once. The three components in the shift statistic can therefore reflect a single disturbance.

\paragraph{Inference within the local sampling period.}
Depthwise separable convolutions, used in MobileNets and Xception, separate spatial filtering from channel mixing~\cite{ghoward2017mobilenets,chollet2017xception}. For a one-dimensional scan, a standard convolution with $a$ input channels, $b$ output channels and kernel width $q$ requires $qab$ weights. Using one spatial filter per input channel followed by pointwise mixing requires $qa+ab$ weights, excluding biases in both cases. If this reduction also shortens execution on the target processor, the resulting time can be allocated to the request decision. MobileNetV3 combines automated search with manual refinement~\cite{howard2019searching}. EfficientNet jointly scales depth, width and input resolution~\cite{tan_efficientnet_2020}. EfficientNetV2 also addresses training time~\cite{tan2021efficientnetv2}. The relevant costs differ across the two processors. Increasing the input resolution of the remote network, for example, can increase both transmission and inference time.

Hardware-aware NAS evaluates candidates subject to the constraints of the target platform~\cite{lu2019nasresource,chittyvenkata2023hwnas}. NetAdapt uses platform measurements to adapt the network~\cite{yang2018netadapt}. SpaceEvo designs the search space for efficient eight-bit inference~\cite{wang2023spaceevo}. The corresponding timing constraint for this paper encompasses local inference, fusion, command generation and scheduling when these computations share a processor. For the Monte Carlo dropout policy, the repeated forward passes contribute to execution time even on steps without a request.

\paragraph{Joint search over architectures and scheduling policies.}
General and evolutionary approaches to NAS provide methods for representing, generating and evaluating candidate architectures~\cite{elsken2019nas,liu2023survey}. In this setting a candidate could specify a pair of networks and the parameters of the request policy. In sequential hyperparameter optimization, a tree-structured Parzen estimator uses completed trials to propose further combinations~\cite{bergstra2011tpe}. Optuna provides an implementation of this procedure~\cite{akiba2019optuna}. Multi-objective reinforcement learning for portrait parsing balances prediction quality with resource requirements and inference latency~\cite{lyu2023multiobjective}. Differentiable multi-objective NAS provides another approach to optimizing several criteria jointly~\cite{sukthanker2025modnas}. For the racing application, an explicit local deadline constraint would exclude infeasible candidates before comparing call rates and maximum cross-track errors. A weighted objective alone could allow a low call rate to compensate numerically for a missed control deadline.

Training two networks and simulating repeated laps for each candidate motivates early screening. ZiCo ranks untrained architectures using gradient variation~\cite{li2023zico}. Resource-aware neuro-symbolic search can incorporate explicit constraints on the architecture~\cite{bellodi2023neurosymbolic}. TinyNS incorporates platform knowledge for deployment on small devices~\cite{saha2024tinyns}. Neuro-symbolic program search has also been applied to driving decisions~\cite{sun2021neurosymbolic}. For a scheduler, the constraint that prevents overlapping requests could be fixed while the search varies the rule for issuing an eligible request. Replaying recorded scans could eliminate rules that exceed the local execution budget. Closed-loop trials would remain necessary to evaluate how each rule changes the subsequent observations.

\paragraph{Incremental information supplied by the remote network.}
Pruning and quantization reduce local storage and computation requirements~\cite{liang2021pruning}. Knowledge distillation trains a smaller network to approximate the predictions of a larger one~\cite{gou2021knowledge}. If the larger network also serves as the cloud estimator, errors shared by the two networks may persist after fusion. The relevant diagnostic is the difference of their predictions on the same scan and its relation to the subsequent local error in~\eqref{eq:fusederror}. Techniques for deploying networks on small devices include joint design of the processor and the inference algorithm~\cite{capogrosso2024machine,lee2020hardware}. Adaptive inference can also accommodate changes in the memory available on the edge device~\cite{li2024flexnn}. A switch between local models may induce a feature increment in an unchanged scene. If the resulting command also changes, the scheduler can respond to the switch itself.

For camera-based perception, YOLO detects objects~\cite{jocher2023ultralytics}. Dist-YOLO extends detection to include estimates of object distances~\cite{vajgl2022dist-yolo}. The KITTI benchmark has been used to characterize the computational cost and distance estimation errors of alternative network configurations~\cite{noauthor_kitti_nodate,xu2026building}. In a vehicle-following application, these measurements could identify distance ranges over which a larger model improves estimation. Deciding whether to request such a prediction also requires the relative speed and the time remaining for corrective action after delivery. Consequently, the call rates measured in LiDAR-based racing cannot be extrapolated directly to this task.

\subsection{Propagation of delayed perception errors through feedback}

Linear systems theory provides the basis for propagating the effect of a correction over subsequent samples~\cite{gabel_signals_1991}. The propagation depends on the controller as well as the plant~\cite{astrom2008feedback,tilbury_control_nodate}. In cruise control, an error in measured speed changes the commanded longitudinal force~\cite{osman2009modelling}. In pure pursuit, the effect of an error in the target offset on commanded curvature depends on the look-ahead distance~\cite{coulter1992implementation}. By~\eqref{eq:pursuit}, at a fixed target distance $D_t=\sqrt{x_t^2+y_t^2}$, an offset change $\Delta y_t$ produces a curvature change $2\Delta y_t/D_t^2$. A change in the tracking law can therefore affect the response statistic of SRP even with identical perception outputs.

Optimal control assigns costs to deviations in state and control effort~\cite{lewis_optimal_2012}. Adding the cost of a request yields the comparison of expected future costs in~\eqref{eq:voi}. Robust and adaptive control address uncertainty in the dynamics~\cite{LWRAC24}. Studies of steering delay relate the effect of a command to the vehicle state at actuation~\cite{murphy1994analysis}. Delay-aware racing control incorporates latency in the controller design~\cite{kalaria2024delay-aware}. Controller synthesis can also account explicitly for the computation required by perception~\cite{hobbs2021perception}. The experiments in this paper hold the reactive controller fixed. Since the scheduler uses changes in its commands, a redesigned controller would require a new comparison of request policies.

\paragraph{Estimation between consecutive replies.}
The dependence of estimation uncertainty on measurement latency has also been studied in power systems~\cite{angioni2019effect}. In the present application, the edge network estimates the change in track features between acquisition and receipt of the remote estimate. Predictor-based continuous-discrete observers propagate a model of the state between samples~\cite{sun2023sampled-data}. Impulsive observers apply corrections at discrete instants~\cite{jaramillo2021robust}. High-gain output feedback with Gaussian processes addresses uncertain nonlinear dynamics~\cite{ma2023high-gain}. Replacing the feature correction in~\eqref{eq:align} with an observer would change both the residual estimation error and the increments in the issued commands. Its internal state would therefore have to be included in a closed-loop analysis of the scheduler.

\paragraph{Temporal dependence induced by reuse of a correction.}
Bounds on perception errors specify a set of possible disturbances to the feedback loop~\cite{wang2021bounding}. Set-based reachability methods propagate this set through the dynamics~\cite{althoff2021set}. Several commands may depend on the same stored correction. The resulting temporal dependence can substantially affect a bound. For example, let $x_0=0$ and $x_{j+1}=-x_j/2+e_j$. If $e_0=e_1=e$ for some $e\in[-1,1]$, then $x_1=e$ and $x_2=e/2\in[-1/2,1/2]$. If $e_0$ and $e_1$ can vary independently in $[-1,1]$, then $x_2=-e_0/2+e_1\in[-3/2,3/2]$. The latter interval bounds the held-error case conservatively because it omits the partial cancellation. In the vehicle, one can preserve the dependence by augmenting the state with the stored correction while allowing the local estimate and the fusion weight to vary at each step.

Zonotopes can represent a common source of uncertainty by using the same bounded coefficient in several components of the augmented state~\cite{girard2005reachability,girard2006compute}. Tools such as JuliaReach support the resulting set propagation~\cite{bogomolov2019juliareach}. Robust reachable sets account for uncertainty in the vehicle dynamics~\cite{ghosh2019robust}. Robustness analysis can further characterize the sensitivity of a linear system's safety to perturbations of the dynamics~\cite{ghosh2021robustness}. Fast ranking of candidate actions under uncertainty can prioritize those requiring further analysis before a deadline~\cite{ghosh2025fast}.

Control barrier functions provide a complementary means of restricting the commands that may be issued while awaiting a reply~\cite{ames2019control}. Verification of learning-enabled systems requires a connection between the assumptions on perception and the behavior of the complete system~\cite{tran2022verification}. In particular, an error bound estimated only on scans selected for transmission may be unrepresentative of the remaining scans. The safety analysis must also cover the intervals in which the local controller operates without a new correction.

\subsection{Scheduling the local controller and the optional inference request}

Automotive timing analysis is directly relevant to the scheduling problem in this paper for two reasons. First, even a request that executes remotely consumes local resources for scan preparation, transmission and reply processing. These operations can interfere with the periodic steering task. Second, the elapsed time from acquisition to first use determines which command can incorporate a correction. A delay of one additional period changes the source age in~\eqref{eq:age} and may also prevent the next request under~\eqref{eq:admission}. The assumptions of a constant local period $T$ and a fixed remote delay $L$ therefore impose requirements on the processor, the onboard network and the remote service. Automotive CPS design explicitly addresses such dependencies between feedback and implementation~\cite{chakraborty2016automotive,goswami2012challenges}.

Resource-aware automotive control design exploits the tolerance of a physical system to variation in input timing~\cite{wanli2016resource-aware}. The admissible variation depends on the dynamics and operating point~\cite{maldonado2019exploiting}. For example, a faster vehicle travels farther during the same delay. Multirate designs allow computations contributing to one control law to execute at different rates~\cite{goswami2013multirate}. In the proposed policies the local loop remains periodic, while the intervals between remote computations vary with the observations and commands.

Nonuniform local sampling can also arise from operating system scheduling~\cite{chang2018os-aware}. If the heading error increases at one degree per second, intervals of 10 and 20\,ms produce increments of $0.01$ and $0.02$ degrees, respectively. The shift term can thus increase even at an unchanged rate of rotation. Recording local sampling intervals would distinguish variation due to scheduling from variation due to the maneuver itself. Replacing increments with estimates of time derivatives would change the policy and would require a separate evaluation.

On an arbitrated network, the time at which a request is issued can differ from its actual transmission time because other streams compete for service~\cite{annaswamy2013arbitrated}. Control tasks can be reorganized to accommodate hybrid communication protocols~\cite{goswami2011re-engineering}. Adaptive switching controllers can respond to changes in communication service~\cite{voit2012adaptive1,voit2012adaptive2}. Switched-system models provide a framework for analyzing the resulting feedback~\cite{liberzon_switching_2003}. For the controller in this paper, relevant modes include operation before the first reply, incorporation of a new correction and reuse of a stored correction. Transitions between modes depend on the pending request, the age of the latest reply and the internal statistics of the scheduler.

\paragraph{Interference between local computation and transmission.}
If the local network and an encoder for outgoing scans share a GPU, encoding a scan during a turn can delay local inference on the following step. Hardware partitioning of NVIDIA GPUs and software reservations for computation and memory bandwidth provide mechanisms for isolating these workloads~\cite{bakita2023hardware,jain2019fractional}. Memory-aware controller design and cache-aware scheduling address the dependence of a task's execution time on preceding memory accesses~\cite{chang2017memory-aware,chang2018cache-aware}. A paired replay of identical scans with the encoder enabled and disabled would quantify this interference for a given trace, independently of the changes in trajectory that a remote correction may induce.

Virtualized real-time services and the corresponding schedulers specify the processor service available to each control application~\cite{masrur2010vm-based,masrur2011designing}. Criticality-aware scheduling maps tasks to resources offering different levels of service~\cite{roy2020goodspread}. Networked control systems can also exploit additional capacity when it becomes available~\cite{balszun2017effectively}. One application would reserve sufficient time for steering in every period and admit a discretionary request only if its preparation fits in the remaining capacity. The implementation would then have to distinguish the number of requests proposed by the policy from the number admitted and transmitted.

\paragraph{Preserving the order of computations.}
Joint controller and architecture specifications and semantics-preserving synthesis address the effect of implementation choices on feedback behavior~\cite{roy2016automated,roy2018semantics-preserving}. For example, suppose a reply and a local control task become ready at the same instant. Reading the reply before computing $u_k$ permits the new correction to affect both $u_k$ and the response statistic on that step. Deferring the read until the next control period can alter both steering and the subsequent request sequence, even with identical network transit times.

Model-based design and verification provide a means of specifying this order~\cite{chang2016model-based,goswami2013model-based}. Iterating between control and platform models can reveal the need to revise task priorities~\cite{roy2018waterfall}. Automotive tool chains and integrated controller synthesis tools must preserve the specified dependencies in the implementation~\cite{waszecki2013how,roy2021tool}. For example, testing~\eqref{eq:align} should verify that each remote result is paired with the edge prediction for the same scan, including when a circular buffer wraps around.

\paragraph{Changes in available resources.}
The software architecture of an electric vehicle and the integration of additional applications determine which resources remain available for inference~\cite{lukasiewycz2013system,minaeva2021control}. Cloud-based schedule management addresses revisions to task and communication schedules when vehicle software is installed or upgraded~\cite{ZhRMC16}. A new perception module could be introduced through such an update. Its subsequent decisions about which scans to transmit would have to respect the revised schedule.

Evolving requirements and uncertain resource demands motivate retaining spare capacity~\cite{ramesh2017specification,mundhenk2017dynamic}. Multiple schedules for vehicle variants can support a common request policy under distinct local execution budgets~\cite{sagstetter2016multischedule}. Battery and semiconductor aging introduce additional changes in operating conditions~\cite{chang2014battery-,chang2015reliable}. If the processor frequency changes to mitigate aging, schedulability at the new frequency determines whether the assumed interval $T$ between local updates remains feasible~\cite{masrur2012schedulability}.

\subsection{End-to-end delay from scan acquisition to actuation}

A mean request rate does not specify the delay experienced by individual requests. Consider two vehicles, each transmitting one scan per twenty control periods on average. One vehicle transmits periodically, while the other transmits several scans in succession followed by a longer interval without requests. Even if the server can sustain the combined mean rate, the latter pattern may introduce queueing. This example applies to a service that permits overlapping requests. Under the single-request constraint of SRP and SRP-o, several vehicles can still generate simultaneous demand, as illustrated in Section~\ref{sec:robotics}.

\paragraph{Acquisition and buffering.}
Studies of vision data transfer for visual servoing and predictable vision processing distinguish the time required for acquisition and transfer from the time required for computation~\cite{geier2016gige,balszun2020predictable,amert2021timing-predictable}. State-dependent stream models can describe changes in arrival patterns across operating modes~\cite{bouillard2009lightweight}. Rate analysis with finite buffers and schedulability analysis of streaming tasks then provide methods for assessing the backlog and waiting time induced by bursts~\cite{maxiaguine2004rate,chakraborty2005new}. A buffer with refresh semantics may replace a queued observation with a newer one~\cite{phan2010modeling}. If a gateway performs this replacement, it must update the scan identifier and the vehicle must retain the corresponding local prediction. Otherwise, the difference in~\eqref{eq:align} will include physical motion between two distinct observations.

\paragraph{Execution-time bounds.}
Automotive timing analysis relates the timing of distributed software to the hardware on which each task executes~\cite{zhang2014timing}. For the scheduling decision, the worst-case execution time depends on the possible program paths and the cache state encountered along them. Separated cache and path analyses account for these dependencies~\cite{theiling2000fast}. Model checking has been used both to estimate worst-case execution time in TIC and to identify worst-case behavior on processors designed for timing analysis~\cite{metta2016tic,becker2018scalable}. For a controller specified in Esterel, the relevant analyses include timing analysis of the multiprocessor implementation and performance debugging of the specification~\cite{ju2010timing,JuHRC08}. Implementations that use a field-programmable gate array (FPGA) also require debugging across the boundary between software and accelerated computation~\cite{geier2020debugging}. For a deployed scheduler, a corresponding analysis would establish which operations on the path from scan acquisition to actuation account for a missed control deadline.

Preparing a request introduces a conditional execution path into a periodic computation. The schedulability of such code depends on which combinations of paths are feasible~\cite{chakraborty2001complexity}. Hierarchical scheduling for control and scheduling of mixed-criticality tasks can protect the processor time reserved for steering~\cite{voit2010optimizing,schneider2013multi-layered}. For event-triggered work, priority assignment determines which tasks can interfere with a newly released request~\cite{lukasiewycz2013priority}. Performance tuning of systems on a chip identifies processing and buffering limits~\cite{MaxiaguineZCW04}. Voltage scaling under buffer constraints relates the required service rate to energy consumption~\cite{maxiaguine2005dvs}. Even at a common call rate, two policies can differ in the energy required for encoding, memory transfers and the scheduling decision.

The local and remote computations synchronize when the controller reads the available results. Composing functional and state-based performance models allows bounds on stream arrivals to be combined with the conditions governing this synchronization~\cite{phan2007composing}. In particular, a single arrival can release the request slot, update the correction and enable another transmission in the same step. Average arrival rates alone omit this dependency.

\paragraph{Transmission opportunities on the vehicle network.}
Mapping tasks to electronic control units determines which intermediate results must be transmitted on the onboard network~\cite{gla2009designing}. Joint optimization of architecture and schedule can change the route and the transmission slots assigned to a stream~\cite{lukasiewycz2012concurrent}. Modular scheduling and schedule integration address the addition of new streams alongside existing traffic~\cite{lukasiewycz2012modular,sagstetter2014schedule}. Scheduled wireless transmission introduces a similar dependence on release times~\cite{jacob2020time-triggered1}. For example, if a gateway forwards pending requests every 10\,ms, a scan ready at 9.9\,ms can leave at 10\,ms. A scan ready at 10.1\,ms waits until 20\,ms. A difference of 0.2\,ms in preparation time has therefore changed the departure time by a full transmission interval. The ceiling in~\eqref{eq:robot-release} describes the analogous effect at the receiving controller.

A FlexRay network illustrates how an event-triggered request can use a scheduled communication service. Network analysis determines the service available to each stream~\cite{hagiescu2007performance}. Constraint-driven synthesis and multi-objective co-optimization use the timing requirements of the control applications to configure that service~\cite{schneider2011constraint-driven,roy2016multi-objective}. Switch schedules determine forwarding opportunities~\cite{lukasiewycz2011flexray}. The dynamic segment permits transmission of variable traffic under a separate scheduling discipline~\cite{schneider2010optimized}. Message scheduling policies and generalized asynchronous time-triggered scheduling determine how releases align with these opportunities~\cite{mundhenk2014policy-based,sagstetter2017generalized}. Thus a low measured call rate may still require capacity to be reserved throughout a lap to bound the delay of any individual request. Schedule extensibility and reconfigurable middleware determine the scope for adding such capacity as requirements evolve~\cite{schneider2011quantification,schneider2014quantifying,majumdar2015reconfigurable}.

Several onboard networks may contribute to a single path~\cite{roy2017hybrid}. The timing of a transfer across time-triggered and event-triggered segments depends on the operating mode, the communication protocols and the retransmission rules~\cite{phan2009timing,masrur2012timing,masrur2011schedulability}. A gateway between Controller Area Network buses can add a priority-dependent wait~\cite{xie2020real-time}. For Ethernet, switches and vehicular gateways such as VEGa can contribute to the delay~\cite{schneider2013compositional,shreejith2017vega}. On a shared 10BASE-T1S medium, a request can incur an additional wait for access to the bus~\cite{xu2026timing}. Service-oriented communication also requires middleware processing~\cite{fraccaroli2023timing}. End-to-end schedulability analysis bounds the aggregate delay~\cite{chakraborty2011timing}. Timing debugging can identify the missed transmission opportunity responsible for a late result~\cite{roy2021timing}. These are alternative implementation paths that could contribute to $L$ in a vehicle. The simulation model abstracts their individual components into one delay.

\subsection{Omitted requests, lost replies and missed control deadlines}

An intentional omission of a cloud request leaves the periodic local update intact. Loss of a reply can block further requests until a timeout releases the occupied slot. A missed steering deadline can instead require the actuator to retain its previous command. Research on flexible controller delays and relaxation of individual signal deadlines motivates separate timing requirements for local commands and remote corrections~\cite{goswami2011co-design,goswami2014relaxing}. An analysis of unavailable information must also specify which sequences of losses can occur~\cite{goswami2013characterizing}.

An $(m,k)$-firm constraint requires at least $m$ jobs to meet their deadlines in each window of $k$ consecutive jobs~\cite{hamdaoui1995dynamic}. Weakly-hard real-time models and tools such as WeaklyHard.jl support the specification and analysis of related restrictions on timing patterns~\cite{bernat2001weakly,vreman2022weaklyhard}. For a remote inference service, the choice of the underlying sequence matters. If the vehicle transmits only one scan per hundred control periods and every request returns on time, all remote jobs meet their deadlines. Most local updates nevertheless receive no new correction. Bounding the interval between corrections requires a restriction on accepted replies per window of \emph{control steps}. A bound on source age additionally requires a limit on the delivery time of accepted observations, as seen in~\eqref{eq:agebound}. The command applied during the intervening periods affects both the performance degradation under missed deadlines and the stability of the loop under consecutive misses~\cite{pazzaglia2018weakly,maggio2020control-system}.

\paragraph{From timing patterns to physical behavior.}
Time-stamped event count automata can describe the relative timing of requests, arrivals and local task releases~\cite{kauer2013formal}. Analysis of platform timing uncertainty can bound trajectory deviations under admissible timing patterns~\cite{hobbs2022safety}. Checks for scheduling-induced safety violations can identify executions that breach a physical constraint~\cite{yeolekar2022checking}. Since SRP and SRP-o depend on the motion of the vehicle, some request sequences permitted by the timing guards alone may be infeasible in closed loop. Including them yields a conservative bound. Statistical hypothesis testing and statistical verification address the probability of exceeding a tracking limit under a specified distribution of circuits, initial conditions, delays and randomized decisions~\cite{ghosh2022statistical,ghosh2024statistical}.

Once the controller's tolerance to timing variation has been established, weakly-hard requirements permit flexibility in assigning execution slots~\cite{xu2023safety-aware1}. Period boosting and compression modify the release times of control tasks~\cite{xu2023safety-aware2}. Statistical methods can also accelerate the synthesis of deterministic schedules~\cite{xu2023statistical}. Scheduler patch synthesis revises decisions that lead to a control safety violation~\cite{yeolekar2025repairing}. For example, if preparation of a cloud transfer delays local steering, assigning priority to the local task could eliminate that interference. Adjusting the sensitivity parameter $\tau$ may reduce the frequency of the conflict without ruling out its recurrence.

Learning-based real-time scheduling, integrated control and scheduling, and safety-guided reinforcement learning for control tasks offer ways to incorporate additional information into scheduling decisions~\cite{bo2021developing,sudvarg2025integrated,ganguli2026scheduling}. A policy with access to the distance to the next bend could request an estimate before the steering command changes appreciably. A comparison with SRP should include the cost of obtaining that information and impose the same admission constraints on both policies. Iterative validation of schedules against machine dynamics in industrial applications provides a related method for assessing the physical consequences of scheduling choices~\cite{turco2026machine}.

\subsection{Validation of timing and perception assumptions}

Virtual prototypes and cross-layer analysis of control software can expose dependencies between implementation timing and physical behavior~\cite{oetjens2014safety,broy2011cross-layer}. Testing with selected components in the loop allows individual sources of delay to be introduced under controlled conditions~\cite{tibba2016testing}. These methods suggest two complementary tests for the proposed policies. Replaying measured delay traces in simulation permits a controlled comparison under identical service conditions. Executing the onboard tasks on the target processor with a live inference service additionally captures the dependence of delay on the requests generated during a maneuver. A change in traffic can alter the time of the next correction, the subsequent trajectory and the demand placed on the service.

Formal digital twins can relate latency to physical safety, as in Soteria~\cite{wilson2025soteria}. End-to-end verification of mixed-criticality systems and physics-informed scheduling with preemptable ROS~2 executors on F1TENTH provide a basis for evaluating which local activities can safely preempt one another~\cite{wilson2024physics-aware,wilson2025physics-informed}. In particular, validation should establish whether admitting a discretionary request affects the next local control deadline under the actual execution policy.

\paragraph{Faults in sensing and computation.}
A timely reply may reproduce an error that originated in the sensor or the processing hardware. Reliability studies connect device faults to their effects on vehicle software~\cite{georgakos2013reliability}. Fault-tolerant control on unreliable hardware and the synthesis and verification of distributed controllers address continued operation in the presence of faults~\cite{goswami2014fault-tolerant,kauer2014fault-tolerant}. Validation under faults can then establish how a particular implementation responds to such conditions~\cite{ghosh2018design}. Decentralized diagnosis can assist in isolating persistent faults~\cite{waszecki2015decentralized}. If a LiDAR scan is corrupted before either network processes it, both estimators can agree on an incorrect heading. The discrepancy $c_s$ may then be small despite a large absolute estimation error.

\paragraph{Integrity of the association between a scan and a reply.}
Automotive architecture security bears directly on the association required by~\eqref{eq:align}~\cite{sagstetter2013security}. Even an accurate estimate can introduce a spurious correction if it is paired with the wrong observation. Lightweight authentication addresses message origin and integrity~\cite{mundhenk2015lightweight}. The application must additionally check the source index and whether the observation is still admissible. Probabilistic model checking addresses system-level risks in automotive architectures~\cite{mundhenk2015security}. Distributed traffic monitoring and anomaly detection can identify unusual message patterns~\cite{waszecki2017automotive,zhao2022can}. Since the proposed policies generate requests in response to driving conditions, a monitor calibrated only on straight segments may classify ordinary cornering traffic as anomalous. Security-aware scheduling under weakly-hard constraints accounts for the time required by such checks~\cite{liang2019security-driven}. These checks form part of the broader assessment of autonomous-system dependability~\cite{ranjbar2026dependability}. For each accepted reply, a complete evaluation should distinguish whether it describes the intended observation, whether it arrived in time and whether it improved the resulting command.

\subsection{Partitioning inference and representing observations}

Edge--cloud platforms offer several possible locations for the execution of a perception model~\cite{cao2021survey}. An onboard Jetson Nano and a server equipped with a GeForce RTX 5060 illustrate the differences in computational resources that a system designer may consider~\cite{nvidia2019nvidia,nvidia2025nvidia}. For the architecture studied in this paper, the onboard processor must sustain the local control rate independently of the availability of the server. Moving additional computation to a faster processor can reduce the time to a usable result only if the reduction in computation time exceeds the additional communication and processing delays. The distinction between throughput and latency is relevant here~\cite{ericsson20225g}. A higher link throughput can shorten the transmission of a scan while leaving the encoding, queueing and inference times in~\eqref{eq:robot-release} unchanged.

\paragraph{Choice of a partition.}
Split computing assigns different portions of a network to different processors, whereas an early exit allows a prediction to be produced before all layers have executed~\cite{matsubara2022split}. Neurosurgeon partitions inference between a mobile device and a server~\cite{kang2017neurosurgeon}. CoEdge distributes the workload across heterogeneous edge devices~\cite{zeng2021coedge}. Other formulations address resource constraints within a single device or the effect of congestion on execution across several partition boundaries~\cite{capogrosso2025lo-sc,kim2025congestion-robust}. The position of a partition affects both execution time and message size. For example, an early convolution in a LiDAR network may map a single input channel to many channels of nearly the same spatial resolution. With a fixed number of bits per activation, a partition after this layer can increase the volume of data transferred even though more computation is performed onboard.

Split execution and early exits have also been studied in the design of learning-enabled edge--cloud CPSs~\cite{capogrosso2024sies}. In such an implementation of the policies proposed here, every scan could be processed up to a local exit. An admitted request would cause the remaining layers to execute remotely. Replacing the local DNN with this exit could change the distribution of the increments in~\eqref{eq:fs}. Moreover, the two estimates would depend on a shared set of layers, which could affect the correlation of their errors. Evaluating this implementation would therefore require re-estimating both the normalization scales and the cross moment in~\eqref{eq:quadratic}.

\paragraph{Representation at the partition boundary.}
The number of bits transmitted at a specified partition can be reduced by adaptive quantization, feature compression for object detection or run-length coding of quantized activations~\cite{li2018auto-tuning,choi2018deep,carra2023dnn}. Distilled split networks and BottleFit learn compact intermediate representations~\cite{matsubara2019distilled,matsubara2022bottlefit}. Cut, Distil and Encode integrates partitioning, training and coding~\cite{sbai2021cut}. I-SPLIT uses network interpretability to guide the choice of a partition~\cite{cunico2022i-split}. Split-Et-Impera supports the design of distributed deep learning applications~\cite{capogrosso2023split-et-impera}. At fixed request times, a reduction in message size can reduce bandwidth consumption. Its effect on steering depends on whether the change in representation alters the numerical correction or advances the first control update at which that correction is available.

Predefined sparsity can reduce the computation required by networks with partitions or early exits~\cite{capogrosso2024enhancing}. Multi-task architectures such as MTL-Split allow several predictions to use the same transmitted representation~\cite{capogrosso2024mtl-split}. A request for a more accurate heading estimate alone may then require the complete intermediate representation. Once that representation is available at the server, returning the track width and wall distance as well may impose little additional communication cost. An extension of SRP that selects individual features would have to account for this shared cost only once.

\paragraph{Information relevant to control.}
Task-driven information bottlenecks provide a criterion for retaining information relevant to estimation and control~\cite{pacelli2019taskdriven}. In cloud robotics, joint design of communication and machine inference allows the downstream task to guide the encoder~\cite{nakanoya2021codesign}. Distributed source coding can exploit dependence among observations under variable bandwidth~\cite{li2023dynamicbandwidth}. Compressive offloading for semantic video segmentation exploits spatial relevance and temporal redundancy~\cite{xiao2022stac}. In the vehicle considered here, both the scan and its local estimate are available to the encoder. One possible design objective is to preserve those components of the discrepancy $f^C_s-f^E_s$ that have the greatest effect on the target in~\eqref{eq:target}. Such a design would also have to account for dependence between the complexity of a scene and the time required to encode it.

\subsection{Scheduling remote inference and using delayed results}

The useful lifetime of remote information varies across applications of cloud robotics~\cite{kehoe2015cloud}. Object models and candidate grasps may remain useful after an update of the estimated pose~\cite{kehoe2013grasping}. In cooperative tracking and mapping, a robot can continue tracking against its current map while a server optimizes a larger map~\cite{riazuelo2014c2tam}. These examples from Section~\ref{sec:robotics} suggest a task-dependent criterion for deciding when an update is necessary. For the racing vehicle, such a criterion could compare a bound on the effect of local error drift on steering with the remaining tolerance in the steering command.

Controller design for edge--cloud perception explicitly addresses the availability of estimates with different accuracies and delays~\cite{zhu2025controllers,ganguli2025trading}. A vision--language--action architecture, CloudEdgeVLA, combines delayed remote representations with current local information~\cite{peng2026cloudedgevla}. In the controller studied here, the two DNNs estimate the same physical variables in the same units. This correspondence permits the subtraction in~\eqref{eq:align}. Applying a similar rule to hidden representations from different networks would require an explicit correspondence between the representations, possibly learned from paired observations.

Sequential offloading policies for robots balance the benefit of using a communication opportunity at the current step against its value at a later step~\cite{chinchali2019offloading}. Dynamic selection of perception models relates inference time and estimation quality to future motion~\cite{ghosh2022dynamicselection}. Periodic subsampling of cloud communication in partitioned CPSs provides a time-driven alternative~\cite{ganguli2025reducing}. In the present work, the local estimator executes at every step. SRP and SRP-o select the observations for which an additional estimate is requested by measuring changes in local perception and in the command already issued. This decision requires neither a learned model of future control costs nor a second evaluation of the local network. Its limitation is that even a large simultaneous change in both signals provides no direct evidence that the cloud DNN will correct a local error.

\paragraph{Events and information age.}
An event-triggered controller evaluates an observed condition to release an update. A self-triggered controller determines the next update time in advance~\cite{heemels2012introduction}. In this paper, the event condition is evaluated at every local sample and governs the probability of issuing an optional request. The control task remains periodic. Age-of-information scheduling accounts for the time of origin of a usable observation~\cite{xu2022aoi-centric}. The refresh condition used here limits the time since a reception. Converting that limit into a bound on the age of the source observation requires the delay assumption in~\eqref{eq:age} or the additional bounds discussed in Section~\ref{sec:extensions}.

\paragraph{Uncertainty and verification.}
Monte Carlo dropout supplies an estimate of prediction dispersion for the alternative trigger in Section~\ref{sec:alternatives}~\cite{gal2016dropout}. To relate dispersion to physical safety, one must also determine how errors affect the actions of the robot. NeuroStrata studies how a neuro-symbolic organization can facilitate testing and verification of autonomous CPSs~\cite{10.1145/3696630.3728500}. In the present design, the admission condition, source-index checks and timer bounds can be tested separately from the two DNNs. Probabilistic verification for networked robots relates uncertainty and delay to admissible actions~\cite{narasimhan2024safe}. A corresponding analysis of the proposed policies would have to characterize the accuracy of accepted corrections and the motion of the vehicle between replies, in addition to verifying the scheduling logic.

\subsection{Provisioning and monitoring a shared inference service}

When robot inference is provided as a service, the allocation of resources at the server contributes to the delay experienced by the robot~\cite{tanwani2020rilaas}. Mobility-aware offloading for swarms must also accommodate changes in connectivity and competing demand~\cite{wang2021mobility}. Surveys of machine learning in cloud environments distinguish the resources required for training from those required to serve a model~\cite{soni2022machine,chan2023deep}. Energy management in data centers can further affect the resources available to incoming requests~\cite{katal2022energy}. The linear term in~\eqref{eq:monthly} corresponds to a charge per request, as illustrated by AWS Lambda pricing~\cite{aws_lambda_pricing}. A provider may also charge for capacity reserved to accommodate bursts, including intervals during which no scan is submitted. The reduction in total cost attributable to a lower CCR therefore depends on the provisioning model.

Storm-RTS addresses the performance of streams processed across multiple sites~\cite{nguyen2023storm-rts}. INVAR considers workload scheduling and resource provisioning at the edge~\cite{wang2024invar}. Joint decisions on computation offloading and service caching also determine whether the required service is available at the selected site~\cite{wang2022a3c-based}. For example, if a model is evicted after a period of inactivity, the first request following that interval may incur an additional loading delay. In this case the request policy influences the distribution of its own future service times, a dependence excluded by the fixed-$L$ model.

\paragraph{Distinguishing changes in model accuracy from changes in timing.}
Asynchronous split learning can reduce communication and computation during training~\cite{chen2021communication}. Federated learning and personalization allow individual devices to adapt their models~\cite{zhang2024towards}. If the onboard model changes between the transmission of a scan and receipt of its reply, the discrepancy computed for that scan may characterize the bias of the previous model. Recording the model version alongside the source index would allow the controller to detect this condition.

Several tools support the measurements required to distinguish these effects. The predictor nn-Meter estimates inference latency on a target device~\cite{zhang2021nnmeter}. ML-EXray helps locate discrepancies between development and deployment~\cite{qiu2022mlexray}. Nazar supports monitoring and adaptation of mobile models~\cite{hao2025nazar}. PEERNet profiles sensing, communication and computation in networked robotic systems~\cite{narayanan2024peernet}. For each large deviation, a diagnostic trace could identify the scan underlying the last correction, record the two estimates for that scan and measure the time from acquisition to first use. With a reference measurement of the vehicle state, this trace would distinguish an inaccurate estimate at the source from an initially accurate estimate that had become obsolete by the time of use.

\Needspace{9\baselineskip}
\section{Concluding Remarks}\label{sec:conclusion}

We have studied when an autonomous system should request a second perception estimate from the cloud while maintaining periodic feedback control onboard. This problem is fundamental to cloud robotics. The robot continues to move during remote computation, and the value of a reply depends on how long the information it supplies remains relevant to the physical task.

In the example of Section~\ref{sec:intro}, the local estimate of 1.10\,m and the cloud estimate of 1.00\,m refer to the same scan. Subtracting their difference from the current local estimate of 0.85\,m gives 0.75\,m. If the cloud estimate was accurate, this correction eliminates a persistent 10\,cm bias but introduces a 10\,cm error if the bias has disappeared. Section~\ref{sec:correction} generalizes this observation by relating the optimal fusion weight to the expected product of the current local error and the signed discrepancy at the source.

The principal contribution of SRP and SRP-o is to use the response of the feedback controller to assess whether a change in perception warrants another request. Both policies compare the product of normalized changes in local estimates and issued commands with a running baseline. They differ in whether the current sample contributes to the statistics used to evaluate it. A separate refresh condition bounds the age of remote information under reliable delivery with fixed delay, even when a persistent bias produces little change in either signal.

On seven evaluation circuits at a delay of 20 steps, SRP issued 34.5\% fewer requests per step than periodic inference every 15 steps. The mean maximum cross-track error decreased by 2.757\,cm and the RMSE increased by 0.088\,cm. SRP-o exhibited a similar tradeoff. The principal dropout configuration attained a smaller mean maximum deviation at more than three times the request rate of SRP.

The single outstanding request limits the nominal rate to one request every 20 steps. SRP averaged one every 23 steps. Comparing adaptive, periodic and randomized policies under identical admission constraints and request budgets would isolate the contribution of scan selection. Further work should characterize correction lifetimes across maneuvers, account for variable delays when several robots share a server and validate the policies on physical vehicles. For safe deployment, the controller must also determine whether it can maintain clearance until a reply becomes usable and, when necessary, adjust steering or speed locally before the reply arrives.

\medskip
\noindent\textbf{Acknowledgments.} Chakraborty's work is partially supported by a Dieter Schwarz Courageous Research Grant. Ganguli also received some support from the Dieter Schwarz Courageous Research Grant and a UNC-University of T\"ubingen Joint Research Grant. 

\pdfbookmark[1]{References}{references}

\end{document}